%% file: main.tex
\documentclass[10pt,letterpaper]{article}
\usepackage{arxiv}
\renewcommand{\shorttitle}{RapidAffine: Compact Traceback and Adaptive SIMD}
\usepackage[round,authoryear]{natbib}
\setcitestyle{authoryear,round,citesep={;},aysep={,},yysep={;}}
\usepackage{setspace}

\usepackage[T1]{fontenc}
\usepackage[utf8]{inputenc}
\usepackage{microtype}
\usepackage{amsmath,amssymb,amsthm}
\usepackage{booktabs,graphicx,array,placeins}
\usepackage{xcolor}
\usepackage[colorlinks=true,linkcolor=blue!45!black,citecolor=blue!45!black,urlcolor=blue!45!black]{hyperref}
\usepackage{url}
\newtheorem{proposition}{Proposition}
\input{math_commands}
\title{RapidAffine: Compact Traceback and Adaptive SIMD Dynamic Programming for Exact Pairwise Alignment}
\author{Siming HUANG\\
The Hong Kong University of Science and Technology (Guangzhou)\\
\texttt{shuang886@connect.hkust-gz.edu.cn}}
\date{}
\hypersetup{pdftitle={RapidAffine: Compact Traceback and Adaptive SIMD Dynamic Programming for Exact Pairwise Alignment},pdfauthor={Siming HUANG}}
\begin{document}
\maketitle
\begin{abstract}
\input{sections/0_abstract}
\end{abstract}
\input{sections/1_introduction}
\input{sections/2_background}
\input{sections/3_compact_method}
\input{sections/4_compact_results}

\input{sections/6_discussion}
\FloatBarrier
\label{page:main-end}
\clearpage
\bibliographystyle{plainnat}
{\small\setlength{\bibsep}{2pt}\bibliography{references}}
\clearpage
\appendix
\counterwithin{table}{section}
\counterwithin{figure}{section}
\counterwithin{equation}{section}
\input{sections/3_method}
\input{sections/3_local_and_batch}
\FloatBarrier
\input{sections/4_experiments}

\FloatBarrier
\input{sections/A_stagewise}

\FloatBarrier
\input{sections/A_uniref90}

\FloatBarrier
\input{sections/5_reproducibility}
\end{document}

%% file: math_commands.tex
\newcommand{\code}[1]{\texttt{#1}}
\newcommand{\Ivert}{I_x}
\newcommand{\Ihoriz}{I_y}

\newcommand{\up}{\mathrm{up}}
\newcommand{\leftcell}{\mathrm{left}}
\newcommand{\diag}{\mathrm{diag}}

%% file: sections/0_abstract.tex
Exact affine-gap alignment is a fundamental dynamic programming problem in computational biology, supporting sequence identity calculation, alignment-based feature construction, and similarity-aware dataset partitioning. On shared-memory multicore CPUs, exact traceback incurs substantial memory traffic, while heterogeneous alignment batches reduce SIMD utilization. We present RapidAffine, a high-performance alignment engine that combines compact score-state checkpoints for deferred reconstruction of all tied predecessors with adaptive inter-sequence SIMD scoring using bounded differences and selective continuation. Checkpointing reduces retained allocation by 77\% relative to dense SIMD for long global alignments. On a 64-core, 128-thread AVX2 processor, prepared UniRef90 scoring approaches 2,000 effective giga-cell updates per second (GCUPS), with local and global throughput gains of 1.90 and 4.53 times over the strongest measured native competitors among Parasail, Opal, and ksw2, respectively. Prepared local scoring reaches 2,878 GCUPS on a dual-socket, 128-core EPYC 7763. An independent batch of 33.6 million sequence pairs achieves a 1.82-fold full-call speedup over Parasail. Frequency-normalized measurements show near-linear physical-core scaling on a fixed-work microbenchmark, and a workload-size analysis guides executor selection. Differential tests reproduce Biopython scores and ordered tied paths on AVX2 and AVX. RapidAffine is available as an installable Python package.

%% file: sections/1_introduction.tex
\section{Introduction}
\label{sec:main-intro}
Pairwise sequence alignment is a fundamental operation in computational biology, from large-scale database searches with MMseqs2 to programmatic sequence analysis with Biopython \citep{steinegger2017mmseqs2,cock2009biopython}. Alignment-derived similarities also support predictive models \citep{saigo2004kernels} and similarity-aware machine-learning partitions \citep{joeres2025datasail}. For example, GraphPart uses a quadratic number of pairwise comparisons to construct an all-versus-all identity graph, enforcing cross-partition thresholds of 30\% in several protein benchmarks \citep{teufel2023graphpart}. Percentage sequence identity depends on the chosen alignment, normalization denominator and gap convention \citep{may2004identity,raghava2006variation}. In this study, sequence identity (SI) is the fraction of identical residue-pair columns among all columns of the selected alignment, including gaps.

These workloads need optimal alignment scores, exact coordinates, or statistics derived from the coordinates. Global and local affine-gap objectives can be evaluated using the classical quadratic dynamic programming (DP) recurrence \citep{needleman1970general,smith1981identification,gotoh1982improved}. Retrieving a path also requires predecessor decisions. In a general-purpose alignment API, tied decisions must remain accessible for repeated traversal and enumeration. A single byte per cell costs 16 MiB for a $4096\times4096$ alignment. Many simultaneous alignments make these writes and allocations a practical throughput limit.

Scores create a complementary opportunity for parallelism. Packing independent sequence pairs into single-instruction multiple-data (SIMD) lanes avoids communication between their recurrences \citep{rognes2011faster,rahn2018generic}. Heterogeneous lengths leave some lanes idle, while narrow integer scores saturate at different positions and can require the same prefix to be computed again at greater precision. These effects matter in sequence-database searches and in the repeated refinement of candidate sets.

RapidAffine combines a compact predecessor-access data structure with an adaptive exact score executor. Its implementation extends the Biopython alignment contract \citep{biopython2026docs}, including deterministic ordered enumeration of optimal paths and SI from a selected path. Two main contributions are:
\begin{itemize}
\item \textbf{Compact traceback with all tied predecessors.} Length-independent score differences and sparse global or rectangular local checkpoints retain sufficient state to reconstruct predecessor masks exactly. With $L$ SIMD lanes and a checkpoint interval $B$, global record density approaches $2/L+4/B$ bytes per cell, and reconstruction cost follows the requested path.
\item \textbf{Adaptive inter-sequence exact scoring.} Prepared profiles, length-aware lane packing and recycling share setup across independent comparisons. A combined global difference recurrence fits eligible protein scores in bytes independently of the absolute score. For local scoring, selective continuation restores the last exact boundary and widens only the remaining suffix when a lane saturates.
\end{itemize}
Runtime AVX2/AVX dispatch preserves the general interface on unsupported inputs. Score-certified pruning, candidate refinement in MMseqs2, and worker scaling provide additional applications of the two designs. We evaluate the published engine against Biopython, Parasail, Opal and ksw2 on variable-length UniRef90 batches, then examine cross-platform Cartesian throughput, controlled traceback and precision ablations, and the interaction of core frequency, memory traffic, SIMD utilization and executor overhead. The appendices develop the proofs, dispatch conditions, validation suites and more extensive measurements.

%% file: sections/2_background.tex
\section{Background and related work}
\label{sec:main-related}
Classical affine-gap alignment computes scores and optimal paths in quadratic time \citep{needleman1970general,smith1981identification,gotoh1982improved}. Subquadratic methods exploit restricted discrete scoring or compressible input \citep{masek1980faster,crochemore2003subquadratic}; conditional lower bounds for edit distance further motivate improvements in numerical representations and memory transfers \citep{backurs2018edit}. Linear-space reconstruction trades retained states for recomputation \citep{hirschberg1975linear,myers1988optimal,huang1991local}. Checkpoints allow adjustable space--time trade-offs \citep{grice1997reduced,wheeler2000optimizing,newberg2008memory}, and cache-oblivious dynamic programming treats data movement as an algorithmic resource \citep{chowdhury2010cache}. Affine-gap path graphs \citep{altschul1986optimal} and compact traceback encodings \citep{wu2021traceback,lopezvillellas2026singletrack} motivate retaining sufficient predecessor information for repeated optimal-path access.

Early SIMD formulations reorganize DP dependencies for packed arithmetic \citep{wozniak1997using,rognes2000sixfold}. Farrar's striped Smith--Waterman method \citep{farrar2007striped}, Parasail \citep{daily2016parasail}, and SSW \citep{zhao2013ssw} improve intra-sequence scoring and traceback. SWIPE, Opal, SeqAn and SWIMM 2.0 provide inter-sequence vectorization and parallel execution \citep{rognes2011faster,opalsoftware,rahn2018generic,rucci2019swimm}. Difference-based methods exploit bounded neighboring scores, from bit-vector edit distance and BitPAl \citep{myers1999bitvector,loving2014bitpal} to Suzuki and Kasahara's affine difference recurrence \citep{suzuki2018introducing}, implemented in ksw2 for global or extension alignment \citep{ksw2software}. RapidAffine uses bounded states for exact predecessor replay and adaptive batch execution under a shared alignment interface.

Diagonal bands restrict the evaluated region \citep{chao1992band}, and admissible score bounds certify safe pruning \citep{spouge1991fast,sandes2018pruning}. Block Aligner uses adaptive SIMD blocks and a greedy restriction of the evaluated region \citep{liu2023block}. Score-dependent exact methods including Edlib, A*PA2, WFA and BiWFA exploit similarity under edit-distance or affine-distance scoring models \citep{sosic2017edlib,grootkoerkamp2024apa2,marco2021fast,marco2023biwfa}. Our certificate uses substitution-matrix maxima and preserves every tied optimum while supplying an arithmetic-width budget. At the system level, CUDASW++4.0 targets GPU protein search \citep{schmidt2024cudasw}, and MMseqs2 couples candidate selection to accelerated protein alignment \citep{steinegger2017mmseqs2}. Section~\ref{sec:main-experiments} evaluates the shared CPU local/global score and traceback contract.

\begin{table}[htbp]
\centering\small
\caption{Alignment interfaces and SIMD organization. Modes are local (L), global (G), and optional search or extension modes. The path column describes the public alignment output contract; RapidAffine and Biopython expose ordered tied-optimum iteration. MMseqs2 normally performs a heuristic candidate search.}
\label{tab:capabilities}
\begin{tabular}{@{}llll@{}}
\toprule
Engine & Exact affine score modes & SIMD organization & Path output\\
\midrule
Biopython & L, G & Scalar DP reference & Tied iteration\\
Parasail & L, G, semiglobal & Within pair & One traceback\\
SWIPE & L & Across targets & Database hits, alignments\\
Opal & L, G, semiglobal & Across targets & One alignment\\
SeqAn3 & L, G, semiglobal & Across pairs (configurable) & Alignment result\\
ksw2 & G, extension & Within pair, differences & One CIGAR\\
RapidAffine & L, G & Within and across pairs & Tied iteration\\
\bottomrule
\end{tabular}
\end{table}

%% file: sections/3_compact_method.tex
\section{Adaptive exact SIMD alignment}
\label{sec:main-method}
RapidAffine selects a computation according to the requested output: one score, an iterable optimal-path representation, or an array of independent scores. Runtime AVX2/AVX dispatch, representability checks, and workload size determine the precision and storage layout; unsupported settings use the general Biopython-compatible alignment routine. Appendix~\ref{sec:dispatch} lists the selection predicates. The following sections develop the numerical states, traceback structure, certified region, and batch execution.

\subsection{Objective and bounded numerical states}
For target $a_1\ldots a_m$ and query $b_1\ldots b_n$, write $s(i,j)$ for the substitution score. Let $M,I_x,I_y$ be substitution, deletion and insertion states, and $S=\max(M,I_x,I_y)$. For global alignment with position-independent signed gap scores $o_a\le e_a\le0$ and $o_b\le e_b\le0$, the maximum-state recurrence is
\begin{equation}
\begin{aligned}
M(i,j)&=S(i-1,j-1)+s(i,j),\\
I_x(i,j)&=\max\{S(i-1,j)+o_b,I_x(i-1,j)+e_b\},\\
I_y(i,j)&=\max\{S(i,j-1)+o_a,I_y(i,j-1)+e_a\}.
\end{aligned}
\label{eq:states}
\end{equation}
An insertion consumes a query residue and a deletion consumes a target residue. Thus a length-$k$ insertion contributes $o_a+(k-1)e_a$, and a deletion analogously uses $o_b,e_b$. The global boundaries are $S(0,0)=0$, $S(i,0)=o_b+(i-1)e_b$, and $S(0,j)=o_a+(j-1)e_a$ for positive $i,j$. Opening from the same gap state is redundant because extension scores are at least as large. To recover tied paths, the predecessor decoder removes such self-opening edges (Appendix~\ref{sec:masks}).

Global scores can grow in magnitude with sequence length. Define first differences $u=S-S_{\up}$ and $v=S-S_{\leftcell}$, where the subscripts denote the preceding cells in each direction, and outgoing potentials $x=I_x(i+1,j)-S$ and $y=I_y(i,j+1)-S$. Subtracting the diagonal score from the three current candidates gives
\begin{equation}
\begin{aligned}
p&=v_{\up}+x_{\up}, \quad q=u_{\leftcell}+y_{\leftcell},\quad z=\max(s,p,q),\\
u&=z-v_{\up},\quad v=z-u_{\leftcell},\\
x&=\max(o_b,p-z+e_b),\quad y=\max(o_a,q-z+e_a).
\end{aligned}
\label{eq:diff}
\end{equation}
\begin{proposition}[Length-independent global difference bounds]
\label{prop:bounds}
Let $h=\max(0,\max_{i,j}s(i,j))$. Under the signed affine-gap regime of Equation~\eqref{eq:states},
\begin{equation}
\begin{aligned}
o_b&\le u\le h-o_a, & o_a&\le v\le h-o_b,\\
o_b&\le x\le e_b, & o_a&\le y\le e_a .
\end{aligned}
\label{eq:bounds}
\end{equation}
The bound on each state is independent of the sequence lengths $m,n$.
\end{proposition}
The proof in Appendix~\ref{sec:diff} constructs alignments differing by one residue to bound each neighboring score. The outgoing potentials are already bounded because their gap scores are no greater than $S$. The dispatcher checks scaled matrix entries, intermediate candidates and the equality tolerance before selecting signed-byte arithmetic. Doubled integral units represent half-integer scores exactly. Translating states by the extension costs removes their inner-loop additions. The absolute global score is recovered by the wider sum $S(m,0)+\sum_{j=1}^n v(m,j)$. Guarded fallbacks retain the established floating-point scoring and path semantics (Appendix~\ref{sec:dispatch}).

\subsection{Compact traceback with deterministic reconstruction}
\label{sec:main-trace}
Equality tests give a three-bit mask of maximum states and two two-bit masks of outgoing gap choices. A lookup reconstructs the incoming predecessor sets, including exact ties. Whenever a gap state attains $S$, its outgoing choice is determined by the gap scores. Thus at most 23 distinct configurations occur for uniform gaps, and five bits suffice for a dense code (Appendix~\ref{sec:masks}).

\begin{figure}[!htbp]
\centering
\includegraphics[width=\linewidth]{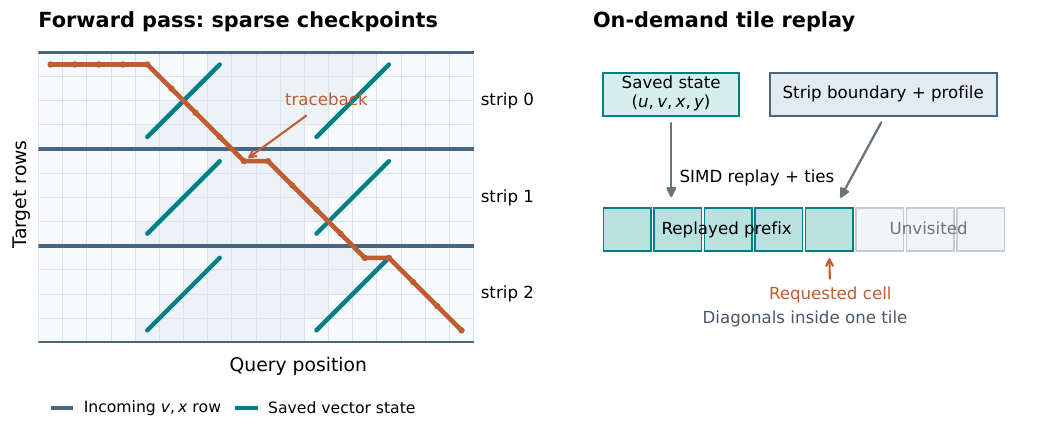}
\caption{Global traceback checkpoints record sufficient state for exact on-demand reconstruction. The forward pass retains strip boundaries and the four difference vectors at tile entries. A later lookup reconstructs the requested predecessor masks.}
\label{fig:checkpoint}
\end{figure}

RapidAffine evaluates global anti-diagonal strips of $L$ SIMD lanes and records the four difference vectors once every $B$ anti-diagonals. It retains two incoming boundary rows per strip. A path object owns these records, the encoded sequences and the substitution profile, allowing later traceback even after aligner attributes change. A requested tile reconstructs exact masks from its checkpoint using the original update and boundary rules (Figure~\ref{fig:checkpoint}). Biopython's alignment iterator accesses these masks through predecessor lookups. With $D=16\lceil(n+L-1)/16\rceil$ padded diagonals and $R=\lceil m/L\rceil$ strips, record storage in bytes is
\begin{equation}
 \mathcal{M}_{\mathrm{records}}=R\left[2(D+2L+16)+4L\left\lceil D/B\right\rceil\right].
\label{eq:compact-records}
\end{equation}
A fixed four-tile cache uses an additional $4LB$ bytes; input and profile costs are linear for a fixed alphabet. With $L=32$ and $B=64$, large-grid density approaches $0.125$ bytes per cell. The forward evaluation costs $O(mn)$. A single monotone path visits at most $m+n$ transitions, so even with cache misses at every predecessor lookup it requires at most $O((m+n)LB)$ additional scalar slots. Counting or enumerating many tied paths may require more replay. Eligible smaller traces use the five-bit dense representation.

\paragraph{Local rectangular checkpoints.} For symmetric gaps, define nonnegative costs $o=-o_a=-o_b$ and $e=-e_a=-e_b$, with $0\le e\le o$. Let $H$ be the local maximum state and $P,Q$ the pre-opening vertical and horizontal potentials:
\begin{equation}
\begin{aligned}
M(i,j)&=H(i-1,j-1)+s(i,j),\\
H(i,j)&=\max\{0,M(i,j),P(i-1,j)-o,Q(i,j-1)-o\},\\
P(i,j)&=\max\{H(i,j),P(i-1,j)-e\},\\
Q(i,j)&=\max\{H(i,j),Q(i,j-1)-e\}.
\end{aligned}
\label{eq:local-potential}
\end{equation}
The boundary states are zero. Because a local alignment may start and end anywhere, striped kernels retain the maxima of match candidates in every tile and lane, in addition to the exact boundaries of rectangular tiles. The left boundary supplies $H$ and horizontal potentials across all rows; the segment boundaries supply the incoming vertical states. These records reconstruct requested predecessor masks and allow discovery of the earliest optimum in Biopython's traversal order. Multiple endpoints trigger exact reachability restoration. The first-path operation additionally counts identities and gap columns directly from ASCII sequences and native integer coordinates, scanning the residues traversed by the path. Appendix~\ref{sec:local-rect} specifies the rebasing, record size and endpoint algorithm.

\subsection{Score-certified evaluation region}
For related inputs, let $A_i,B_j$ be the prefix sums of the nonnegative row and column substitution maxima for the actual residues. With nonpositive gap scores, the score of any path through $(i,j)$ is bounded by
\begin{equation}
 C_{ij}=\min(A_i,B_j)+\min(A_m-A_i,B_n-B_j).
\label{eq:certificate}
\end{equation}
Given the score $F$ of a feasible alignment, every cell with $C_{ij}<F$ can be excluded from all optimal paths. Equality is retained. The monotone prefix sums give a row interval, tightened globally by compulsory gap costs. The normalized state loss $A_i-S(i,j)$ has nonnegative transition increments, so a remaining loss budget below 255 permits safely saturated unsigned-byte loss arithmetic. Profitability screens select the certified region when its expected area is small, and otherwise select dense evaluation. Appendix~\ref{sec:band} gives the proof, gap adjustment and dispatch screens.

\subsection{Adaptive inter-sequence scoring}
\label{sec:main-batch}
\begin{figure}[!htbp]
\centering
\includegraphics[width=\linewidth]{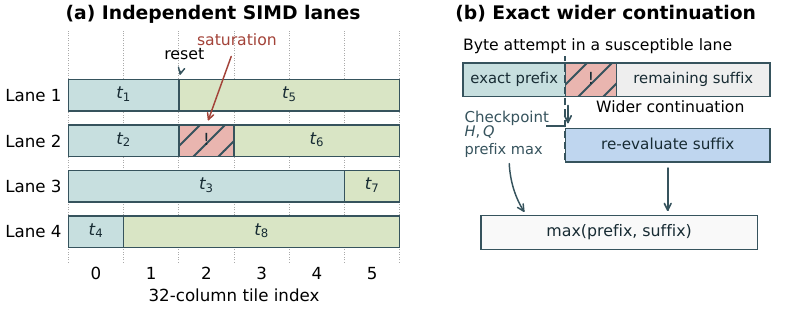}
\caption{Adaptive local batch execution (schematic, four representative lanes). Finished lanes accept new independent targets; saturated lanes use a saved exact boundary for wider continuation. The last exact prefix optimum is combined with the wider suffix optimum.}
\label{fig:adaptive-batch}
\end{figure}

The caller creates a reusable target profile with \code{prepare\_score\_targets}. The batch method \code{score\_many} takes a query and the prepared target collection. Independent alignments occupy SIMD lanes (32 on AVX2 and 16 on AVX), so their affine recurrences require no inter-lane dependency propagation. Small temporal tiles share in-register states and a profile supplies substitution scores for the current query residue. Related target grouping and feasible-score estimates direct likely high-scoring groups to wider arithmetic. Length ordering reduces padding; lane recycling assigns a new target when a lane finishes, resetting its incoming boundary states and running optimum while preserving the target index (Figure~\ref{fig:adaptive-batch}).

For uniform global batches with symmetric nonnegative costs $o,e$ as defined above, shifted differences $U=u+e$, $V=v+e$, $X=x+e$, $Y=y+e$, together with $K_x=V+X$ and $K_y=U+Y$, yield the combined update
\begin{equation}
\begin{aligned}
Z&=\max(s+2e,(K_x)_{\up},(K_y)_{\leftcell}),\\
U&=Z-V_{\up},\quad V=Z-U_{\leftcell},\\
K_x&=\max(Z+e-o,(K_x)_{\up})-U_{\leftcell},\\
K_y&=\max(Z+e-o,(K_y)_{\leftcell})-V_{\up}.
\end{aligned}
\label{eq:batch-global}
\end{equation}
The signed-byte bounds include $2(e-o)\ge-128$ and $h+o+e\le127$; further matrix and gap conditions appear in Appendix~\ref{sec:global-batch}. This recurrence eliminates two separate gap-state variables while preserving exact scores after lane resets.

Local scoring uses the nonnegative recurrence in Equation~\eqref{eq:local-potential}. In the adaptive local kernel, susceptible lanes retain exact left-boundary scores and gap potentials together with the running optimum before a 32-column tile. If byte saturation occurs, a wider suffix computation begins at the last exact saved boundary and discards the saturated tile's states. The maximum of the saved prefix optimum and the recomputed suffix optimum equals a complete wider calculation by induction on the remaining cells. Regrouping retries by remaining length recovers lane utilization. On the common integer protein grid ($o=10$, $e=1$, maximum substitution at most 11), checked nonnegative bytes use ordinary signed addition and subtraction. An incoming score capable of wrapping under a positive substitution must be at least $128-11=117$; the lane maximum therefore already activates the conservative retry threshold. Returning lanes whose running maximum is below 117 preserves exactness. Appendix~\ref{sec:continuation} gives the full guards and retry policy. Every completed score is scattered to its original target index.

%% file: sections/4_compact_results.tex
\section{Experimental evaluation}
\label{sec:main-experiments}
\subsection{Setup and correctness}
We measure exact pairwise comparisons on a Ryzen Threadripper PRO 5995WX (64 physical cores, 128 hardware threads, AVX2) and a dual-Xeon E5-2697 v2 server (24 cores, 48 hardware threads, AVX). The implementation uses GCC 13.3.0 and \code{-O3}. Each worker is pinned to a hardware thread, occupying distinct physical cores before simultaneous multithreading (SMT) siblings. Thus 64 and 128 workers on AMD exercise physical cores and full SMT, respectively; the corresponding Xeon configurations are 24 and 48 workers. The AMD host exposes one NUMA node and eight 32-MiB shared last-level cache domains. The dual-socket Xeon introduces socket-local memory and cross-socket traffic; immutable shared profiles and pinned workers reduce redundant construction, while NUMA placement is left to the operating system. Synthetic full products draw separate targets and queries from 32 random families, including fixed lengths 1024 and 4096, with 0.85 copying probability from the family prototype. An unrelated length-1024 product and a variable-length set of 316 reviewed human proteins supplement these workloads \citep{uniprot2025knowledgebase}. All performance grids use BLOSUM62 \citep{henikoff1992amino}, opening $-10$, and extension $-1$ or $-0.5$ as indicated. Appendix~\ref{sec:cartesian} records the input manifests and benchmark settings.

Score-only timing includes the complete ordered output array and any target preparation. First-path-plus-SI retrieves a complete optimal alignment and counts identical residue pairs as a fraction of alignment columns. Effective GCUPS divides the sum of logical full-grid cell counts by elapsed seconds and $10^9$, so equivalent completed comparisons share the numerator even when pruning, padding and replay alter physical work. Native Parasail provides an exact CPU comparator covering general protein substitution matrices, local and global affine objectives, and traceback \citep{daily2016parasail}. We select its strongest verified measured configuration for each matched scoring grid and operation. We additionally benchmark Opal (inter-sequence SIMD) and ksw2 (global difference DP) with matched protein substitution scores, and use MMseqs2 for candidate refinement. The certified-pruning control retains the BLOSUM62 objective and tied-path contract, which differs from edit-distance and affine-distance evaluation models.

The differential corpus covers 20,600 independent alignment cases on AVX2 and AVX, including exact coordinates of tied paths, path counts, scores and alignment statistics. The four ISA/build configurations also pass the 24,119 exact batch-versus-individual score checks and 167 alignment unit tests. Both tested counting implementations agree on 5,000 direct-versus-general cases. These checks cover numerical boundaries, heterogeneous lengths, profile reuse, tied-path enumeration, recycling, and saturation, alongside the general Biopython interface (Appendix~\ref{app:stages}).

\input{sections/5_applications}
\subsection{Cross-platform throughput and traceback}
The Cartesian grids complement the real-data comparison with half-integer saturation regimes, long-sequence traceback, and an older AVX-only dual-socket system.

\begin{table}[!htbp]
\centering
\small
\caption{Selected exact comparison throughput (effective GCUPS). The host/workers column gives the pinned worker count. The Cartesian products contain 16.8 million (1024-sustained), 4.2 million (1024-large), and 99,856 (Human) pairs. RapidAffine rates are medians; Parasail is the strongest valid recorded native rate for the matching workload and operation. Integer extension is $-1$, half-integer extension is $-0.5$. Appendix~\ref{sec:experiments} reports the full grids.}
\label{tab:main-rate}
\setlength{\tabcolsep}{3pt}
\begin{tabular}{@{}lllrrr@{}}
\toprule
Operation & Corpus & Host/workers & RapidAffine & Parasail & Ratio\\
\midrule
Local score & 1024-sustained & AMD/64 & 2,128.4 & 793.2 & $2.68\times$\\
Local score & 1024-sustained & AMD/128 & 1,974.1 & 938.2 & $2.10\times$\\
Global score & 1024-sustained & AMD/64 & 1,958.2 & 372.2 & $5.26\times$\\
Global score & 1024-sustained & AMD/128 & 1,908.7 & 413.5 & $4.62\times$\\
Local score ($-0.5$) & 1024-sustained & AMD/128 & 1,409.6 & 494.9 & $2.85\times$\\
Local path + SI & 1024-large & AMD/128 & 760.5 & 315.2 & $2.41\times$\\
\midrule
Local score & Human & AMD/128 & 1,363.2 & 829.0 & $1.64\times$\\
Global score & Human & AMD/128 & 1,367.9 & 257.8 & $5.31\times$\\
Local path + SI & Human & AMD/128 & 753.2 & 202.4 & $3.72\times$\\
\midrule
Local score & 1024 & Xeon/48 & 222.8 & 156.4 & $1.42\times$\\
Global score & 1024 & Xeon/48 & 232.1 & 54.8 & $4.24\times$\\
Local path + SI & Human & Xeon/48 & 166.5 & 75.1 & $2.22\times$\\
\bottomrule
\end{tabular}
\end{table}
Table~\ref{tab:main-rate} shows that the fixed-length 1024-sustained workload reaches higher RapidAffine local throughput with 64 workers (2,128 effective GCUPS) than with 128 hardware threads (1,974 GCUPS). Bounded global differences reach 1,909 GCUPS at 128 workers, 4.62 times the native comparator. The two local sustained repetitions span 2,116.7--2,140.0 and 1,969.7--1,978.5 GCUPS at 64 and 128 workers; the corresponding global ranges are 1,952.1--1,964.4 and 1,905.0--1,912.3. With more heterogeneous lengths and saturation behavior, Human retains gains for both global scoring and first-path-plus-SI. The AVX-only Xeon also benefits from the narrower data representations, including 4.24-fold global scoring and 2.22-fold Human path-and-SI improvements at full hardware-thread concurrency. Appendix Tables~\ref{tab:trace-si}, \ref{tab:local-integer}, \ref{tab:global-batch}, and \ref{tab:local-half} and Appendix Figure~\ref{fig:final-comparison} report the other configurations. On dual-socket EPYC 7763, local prepared throughput increases from 1,640 to 2,878 GCUPS across 64 to 128 physical cores, and coarse threads achieve 2,351 full-call GCUPS on the large stream. A limited 16-core EPYC 7K62 allocation extends architectural coverage (Appendix~\ref{sec:remote-hosts}).

\paragraph{Traceback storage and precision controls.}
The same-source controls isolate checkpoint selection, continuation with adaptive recycling, and checked byte arithmetic. Table~\ref{tab:trace-main} summarizes the traceback trade-off. Retained allocation and the independent Linux peak-resident-growth measurement use separately matched metrics. The tie-heavy iterator test shows construction falling from 14.65 to 8.02 ms at length 8192, with retrieval of the next 63 paths rising from 1.11 to 1.31 ms. Appendix~\ref{sec:throughput} details these measurements.

\begin{table}[htbp]
\centering\small
\caption{Compact traceback on equal-length global protein pairs with extension $-0.5$. Internal controls compare the same source with checkpoints disabled or enabled. External peak resident growth compares native Parasail first-path retrieval with RapidAffine on matched inputs. Rates are effective GCUPS; allocation and resident growth are MiB.}
\label{tab:trace-main}
\begin{tabular}{@{}llrrr@{}}
\toprule
Metric (length) & Comparator & Baseline & RapidAffine & Improvement\\
\midrule
Retained allocation (4096) & Dense SIMD & 11.01 & 3.13 & $3.52\times$\\
Retained allocation (8192) & Dense SIMD & 41.02 & 9.25 & $4.43\times$\\
First path, 128 workers (8192) & Dense SIMD & 199.37 & 449.36 & $2.25\times$\\
Peak RSS growth (4096) & Parasail scan-16 & 32.46 & 2.67 & $12.16\times$\\
Peak RSS growth (8192) & Parasail scan-32 & 256.39 & 8.87 & $28.90\times$\\
\bottomrule
\end{tabular}
\end{table}

On a 16-query sample, 71.4\% of half-integer local pairs require a byte retry, compared with 3.125\% for integer costs. Enabling continuation and recycling raises throughput from 810.4 to 1,393.2 GCUPS on 1024-large (1.72 times). Checked nonnegative arithmetic improves the corresponding integer product from 1,870.3 to 1,949.6 GCUPS (1.04 times). Appendix Table~\ref{tab:controlled} gives the controlled experiments.

As an additional result, certified pruning retains only 0.32\% of the global grid on near-identical 8192-residue pairs; all 512 checked scores and first paths match dense controls. Appendix~\ref{sec:ablations} distinguishes effective logical throughput from executed work and reports the complete comparison.

\input{sections/4_parallel_scaling}

%% file: sections/5_applications.tex
\subsection{Variable-length UniRef90 query batches}
\label{sec:applications}
We use the public RapidAffine 0.1.0 package for exhaustive scoring and alignment retrieval on UniRef90 representative sequences \citep{suzek2015uniref,rapidaffine2026}. A deterministic full scan of release 2026\_03 (121.5 million representatives) selects 512 standard-amino-acid proteins in each of four length strata (64--255, 256--511, 512--1023, and 1024--2047 residues), assigning disjoint halves by accession hash. The $1024\times1024$ grid contains 1,048,576 pairs and $4.207\times10^{11}$ logical cells. We use BLOSUM62 and integer gap scores $-10/-1$. Appendix~\ref{sec:uniref} describes the sampling and execution boundaries.

Table~\ref{tab:uniref90} compares all score outputs with native Parasail 2.6.2, Opal (AVX2), and ksw2 (SSE4.1, global score-only generic substitution matrix, no band or Z-drop). Opal uses its two documented overflow policies; Parasail screens scan and striped kernels with saturation, direct 16-bit, and direct 32-bit precision. We select the strongest median per operation, worker count and timing scope. Both Opal policies and ksw2 reproduce every score of the matching reference arrays. The local score arrays from RapidAffine agree elementwise with official Biopython, and the global score-array hashes and first-path SI sums also agree. Five interleaved repetitions of RapidAffine and the strongest Parasail variants assess run-to-run variability; Appendix Table~\ref{tab:real-dispersion} reports sample counts and ranges for the selected configurations.

\begin{table}[htbp]
\centering\small
\caption{UniRef90 exhaustive throughput (effective GCUPS). Columns indicate pinned workers. Panel A includes Python task/profile preparation and alignment, or the native internal interval after loading/encoding and sorting. Panel B adds worker creation and result collection, and native FASTA loading. Python loads FASTA before timing. Opal and ksw2 materialize ordered score arrays; native Parasail returns score checksums. MMseqs2 uses prepared databases and writes endpoint or backtrace DB output. The pair operation was measured locally; batch covers global scores. The selected configurations and repeat ranges are recorded in Appendix~\ref{sec:uniref}.}
\label{tab:uniref90}
\setlength{\tabcolsep}{5pt}
\input{tables/uniref90-main-table}
\end{table}
\input{sections/5_uniref_interpretation}

\paragraph{Independent-query stream.} To evaluate sustained work with distinct inputs, we re-sample the complete UniRef90 release using the same strata and hash priority, retaining 1,024 queries and 2,048 targets per stratum. The disjoint sets contain 4,096 queries and 8,192 targets, yielding 33,554,432 comparisons and $1.348\times10^{13}$ logical cells. Each query is evaluated once against the complete target collection. This larger batch amortizes worker creation without repeating identical query/profile blocks. All measured checksums agree. Table~\ref{tab:stream} reports three full-product repetitions per configuration. These experiments quantify sustained exhaustive scoring; the length-stratified samples do not supply curated homology labels.

\begin{table}[htbp]
\centering\small
\caption{Independent UniRef90 queries against 8,192 targets. Rates and ranges are effective GCUPS; elapsed seconds include complete worker startup and result collection. All workers execute the same 33.6-million-pair local scoring grid.}
\label{tab:stream}
\input{tables/uniref90-stream-rows}
\end{table}
\input{sections/5_stream_interpretation}

\begin{figure}[!htbp]
\centering
\includegraphics[width=.95\linewidth]{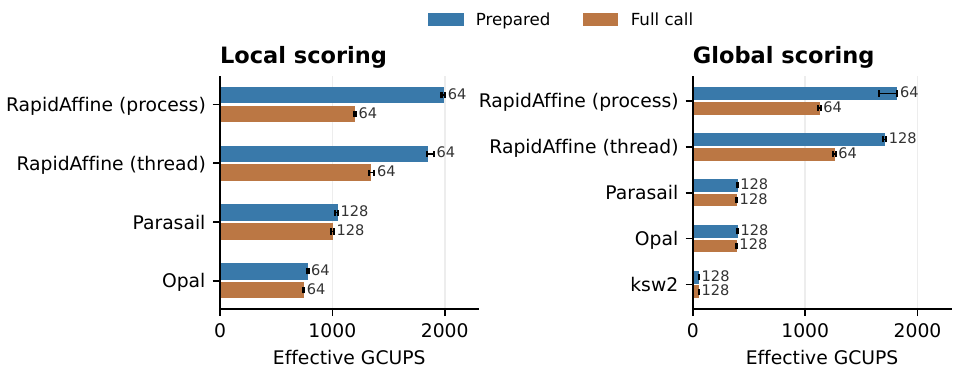}
\caption{Best measured worker configuration for each engine and timing boundary on the small UniRef90 grid. Numbers at bar ends indicate the selected worker count; error bars show the full range over repeats. Both axes use the same throughput scale.}
\label{fig:best-workers}
\end{figure}

\paragraph{Additional applications.} A standalone adapter refines candidate pairs exported by MMseqs2, reproducing all admitted scores and optionally retrieving exact alignment coordinates and SI. Appendix~\ref{sec:uniref} reports this pipeline and the fixed-work scaling protocol. Section~\ref{sec:parallel-analysis} examines the measured startup cost, sampled frequency and SMT trade-off.

%% file: tables/uniref90-main-table.tex
\begin{tabular}{lrrrrrr}
\toprule
& \multicolumn{2}{c}{Local score} & \multicolumn{2}{c}{Global score} & \multicolumn{2}{c}{Local path + SI}\\
\cmidrule(lr){2-3}\cmidrule(lr){4-5}\cmidrule(lr){6-7}
Backend & 64 & 128 & 64 & 128 & 64 & 128\\
\midrule
\multicolumn{7}{l}{\textit{A. Prepared or native alignment interval}}\\
Biopython 1.89 & 6.0 & 9.9 & 16.3 & 24.8 & 2.5 & 3.3 \\
RapidAffine (pair) & 876.6 & 1,027.7 & -- & -- & 535.9 & 648.8 \\
RapidAffine (process) & 1,989.9 & 1,874.0 & 1,815.7 & 1,789.1 & -- & -- \\
RapidAffine (thread) & 1,850.5 & 1,785.8 & 1,678.8 & 1,713.8 & -- & -- \\
Parasail 2.6.2 & 786.1 & 1,047.5 & 344.4 & 397.4 & 340.5 & 428.8 \\
Opal & 785.4 & 742.0 & 396.9 & 400.8 & -- & -- \\
ksw2 & -- & -- & 52.4 & 54.4 & -- & -- \\
MMseqs2 forced & 153.0 & 152.6 & -- & -- & 114.6 & 114.5 \\
\midrule
\multicolumn{7}{l}{\textit{B. Full call (including startup and collection)}}\\
Biopython 1.89 & 6.0 & 9.8 & 16.2 & 24.4 & 2.5 & 3.3 \\
RapidAffine (pair) & 697.9 & 634.6 & -- & -- & 460.4 & 468.6 \\
RapidAffine (process) & 1,200.9 & 862.3 & 1,134.6 & 829.7 & -- & -- \\
RapidAffine (thread) & 1,341.1 & 1,070.5 & 1,261.6 & 1,036.9 & -- & -- \\
Parasail 2.6.2 & 769.8 & 1,009.9 & 341.8 & 393.0 & 333.5 & 412.9 \\
Opal & 748.5 & 704.4 & 388.0 & 389.6 & -- & -- \\
ksw2 & -- & -- & 52.3 & 54.2 & -- & -- \\
MMseqs2 forced & 153.0 & 152.6 & -- & -- & 114.6 & 114.5 \\
\bottomrule
\end{tabular}

%% file: sections/5_uniref_interpretation.tex
Prepared RapidAffine scoring reaches 1,990 GCUPS locally and 1,816 GCUPS globally at 64 workers. Its speedup over the strongest tested native method at equal worker count is 2.53 and 4.57, respectively. Selecting the best worker count independently for every implementation gives 1.90-fold local and 4.53-fold global gains. Opal is the strongest measured global inter-sequence comparator, whereas native Parasail's local striped kernel benefits from simultaneous multithreading. Direct global scan-16 nearly doubles Parasail's rate relative to its saturated configurations.

Full-call local throughput at 128 workers initially favors Parasail over fork-based RapidAffine, whose profile-sharing processes incur substantial startup and collection overhead. The scoring fast path releases the GIL. A pinned Python thread group sharing profiles initially has lower parallel throughput with 128-target chunks; increasing its chunk size to 1,024 improves throughput and reduces coordination. Its best full-call local rates are 1,341 and 1,071 GCUPS at 64 and 128 workers, respectively. Across worker counts the best local full-call gain is 1.33 times the strongest native result. With coarse task groups, global threads also improve the best full-call rate to 1,262 GCUPS (3.21 times the best native full-call result). Prepared rates favor processes for both modes.

%% file: tables/uniref90-stream-rows.tex
\begin{tabular}{rlrrrl}
\toprule
Workers & Engine & Prepared & Full & Wall (s) & Full range\\
\midrule
64 & RapidAffine (process) & 1,955.3 & 1,712.1 & 7.87 & 1,700.9--1,761.4 \\
64 & RapidAffine (thread) & 2,016.5 & 1,884.9 & 7.15 & 1,878.5--1,901.3 \\
64 & Parasail & 762.4 & 761.4 & 17.71 & 756.2--773.0 \\
64 & Opal & 819.4 & 807.3 & 16.70 & 807.0--810.8 \\
128 & RapidAffine (process) & 1,923.6 & 1,630.8 & 8.27 & 1,615.5--1,662.7 \\
128 & RapidAffine (thread) & 1,926.8 & 1,784.9 & 7.55 & 1,783.3--1,792.8 \\
128 & Parasail & 1,039.9 & 1,037.7 & 12.99 & 1,031.2--1,049.5 \\
128 & Opal & 769.6 & 758.9 & 17.77 & 758.4--759.7 \\
\bottomrule
\end{tabular}

%% file: sections/5_stream_interpretation.tex
With a coarse pinned thread group, RapidAffine completes the larger grid in 7.15 s at 64 workers (7.87 s using processes), compared with Parasail's best 12.99 s at 128 workers and Opal's best 16.70 s at 64 workers. The best-configuration full-call gains are 1.82 and 2.34, respectively. Opal and both RapidAffine executors match the ordered score-array hash; every Parasail checksum agrees.

%% file: sections/4_parallel_scaling.tex
\subsection{Parallel scaling and performance analysis}
\label{sec:parallel-analysis}
\begin{figure}[htbp]
\centering
\includegraphics[width=.73\linewidth]{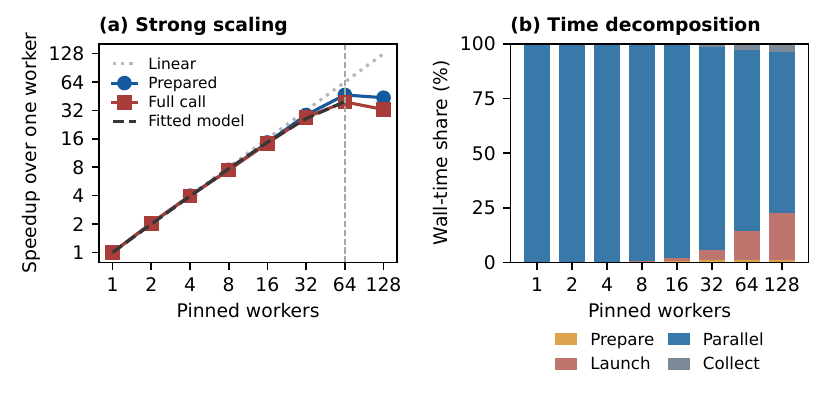}
\caption{Fixed-work strong scaling with four repeated computations per query/profile block. Prepared includes profile setup and execution; full call adds worker startup and result collection. The fitted model covers physical cores through 64 workers; 128 adds SMT siblings.}
\label{fig:uniref90-scale}
\end{figure}

\paragraph{Physical cores, clocks and SMT.} On the fixed-work local microbenchmark (four repetitions per query/profile block), prepared speedup reaches $46.7\times$ on 64 physical cores and $43.6\times$ with 128 SMT workers; full-call speedup is $39.4\times$ and $32.8\times$, respectively (Figure~\ref{fig:uniref90-scale}). Median worker launch rises from 0.122 to 0.241 s; worker computation/coordination ratios exceed 200 and CPU occupancy remains above 99\%. Three new repetitions sample Linux hardware-feedback frequency \citep{linuxcpufreq} during execution. At 1, 64 and 128 workers, median clock rates are 4.494, 3.279 and 2.894 GHz and parallel rates are 46.7, 2,180.1 and 2,039.6 GCUPS. Normalizing by physical cores and clock yields 10.39, 10.39 and 11.01 cells/core/cycle. Thus 64-core clock-normalized efficiency is approximately 100\%; SMT increases per-cycle throughput by 6\% while lowering frequency. On the independent-query stream, RapidAffine and Parasail gain 8\% and 59\% per physical-core cycle with SMT, respectively. Intra-pair propagation can leave execution slots available to a sibling, whereas inter-pair lanes avoid cross-lane dependencies. Shared cache and issue resources can also affect both engines. Appendix~\ref{sec:hpc-details} reports samples and the measurement boundary.

\paragraph{Compute and retained-record traffic.} Let $c(p)=\min(p,64)$, and $f(p)$ be the sampled mean core frequency. Disassembly of the shipped global and local byte loops gives 36 vector arithmetic instructions per four 32-lane updates, or $I_{\rm vec}=9$. Using the four vector execution pipes of Zen 3 \citep{amd2020optimization} gives an optimistic arithmetic roof
\begin{equation}
 C_{\rm peak}(p)=c(p)f(p)\frac{32\cdot4}{9}.
\label{eq:compute-roof}
\end{equation}
At 64 workers the observed local/global rates reach 73\%/65\% of their respective 2,984/3,052-GCUPS roofs; memory operations, dependencies and packing are additional costs. STREAM-style triad bandwidth is 115 GB/s at 64 workers and 113 GB/s at 128. A record-stream intensity of $1/d$ cells per byte gives a conditional bandwidth budget $B_p/d$, giving a two-resource model $R\lesssim\min(C_{\rm kernel},B_p/d)$ for an idealized one-transfer record stream, where $C_{\rm kernel}$ is the arithmetic roof of the applicable kernel: 115 GCUPS for dense one-byte records, 184 for five-bit records and 920 for asymptotic $d=0.125$ checkpoint records at 64 workers. The reduction in retained writes and the observed first-path gain in Table~\ref{tab:trace-main} are consistent with this traffic model. The score-array interface has 43,431 logical cells per application byte; internal state and profile traffic require their own measurement.

For the byte kernels, an accounting decomposition is $R_{\rm eff}=C_{\rm peak}\eta_{\rm pad}\eta_{\rm retry}\eta_{\rm exec}$. Here $\eta_{\rm pad}=W/W_{\rm scheduled}$, $\eta_{\rm retry}=W_{\rm scheduled}/(W_{\rm scheduled}+W_{\rm retry})$ uses byte-equivalent executed work, and the residual includes state traffic, dependence and scheduling. Reconstructing the global length-group schedule gives $\eta_{\rm pad}=0.950$ on the small sample and 0.994 on the large stream. For the eligible global byte path the retry factor is one. The local retry counts and continuation control quantify sensitivity to narrower precision (Appendix~\ref{sec:ablations}).

\paragraph{Executor amortization.} For fixed target profiles and workers, we approximate full-call time by $T(W,p)=O_p+W/R_p$, where the fitted intercept captures fixed costs and the slope includes variable computation and result handling. The crossing of executors $a,b$ is $W^*=(O_a-O_b)/(1/R_b-1/R_a)$. Three interleaved repeats on eight nested independent-query sets against 1,024 targets give fitted thread-versus-Parasail crossings at 95.8 and 348.1 billion cells for 64 and 128 workers; the corresponding process thresholds are 270.0 and 1,053.9. The observed crossings bracket these estimates. Coarse threads have a smaller fitted intercept and higher fitted rate than the process configuration throughout this fixed-target sweep, so no positive process/thread crossing is predicted. This explains why worker lifecycle, task granularity and long-batch amortization matter even when the SIMD kernel releases the GIL. Appendix~\ref{sec:hpc-details} gives the fitted rates and measured ranges.

%% file: sections/6_discussion.tex
\section{Limitations and future work}
\label{sec:main-limitations}
Dense affine-gap dynamic programming remains quadratic. Checkpointing reduces record density but introduces replay; multiple local endpoints can require dense reachability restoration. The optimized arithmetic and batch profiles require a guarded scoring and alphabet layout. Certified pruning depends on the feasible-score bound. Our variable-length UniRef90 experiments evaluate exact computational objectives, while biological alignment quality and sensitivity require known homologous relationships and reference annotations. The frequency-normalized scaling experiment uses sampled hardware-feedback clock rates. Per-instruction IPC and cache-miss counters would further resolve execution-resource contributions. Wider CPU/GPU comparisons, including additional inter-sequence engines such as SWIPE and SeqAn3, can clarify these effects. Native integration of the batch engine and persistent worker groups are promising for query-by-query search pipelines.

\section{Conclusion}
\label{sec:main-conclusion}
RapidAffine retains sufficient state for exact tied-predecessor access and adapts independent SIMD comparisons to their numerical and workload bounds. The compact traceback representation reduces memory use, while the adaptive score executor increases sustained throughput against both intra- and inter-sequence SIMD baselines. The UniRef90 results show how task granularity and worker startup affect complete-call performance.

\paragraph{Software, reproducibility and AI use.} RapidAffine 0.1.0 is available from the \href{https://pypi.org/project/rapidaffine/0.1.0/}{versioned PyPI release} \citep{rapidaffine2026}. Companion archives contain the implementation, fixed input corpora, source revisions, benchmark scripts, raw measurements and validation logs (Appendices~\ref{sec:reproducibility} and~\ref{sec:uniref}). AI-assisted coding and writing tools were used in development and manuscript preparation. The reported measurements come from recorded program runs.

%% file: sections/3_method.tex
\section{Derivations and implementation details}
\label{sec:method}
\subsection{Unified dispatch}
\label{sec:dispatch}
Table~\ref{tab:dispatch} specifies the RapidAffine runtime dispatch across ISA, requested output, scoring predicates and estimated work. These are the detailed selection thresholds for the overview in Section~\ref{sec:main-method}.

\begin{table}[!h]
\centering\small
\caption{Dispatch of matrix-scored affine Gotoh operations in the RapidAffine default configuration. Other score models use the general upstream Biopython routine. Here $m,n$ are input lengths, $L=32$ (16) denotes byte lanes on AVX2 (AVX), and $W=L/2$ denotes word lanes. A certified band is attempted ahead of the dense single-pair paths. More restrictive numerical predicates and allocation bounds are checked in the implementation.}
\label{tab:dispatch}
\setlength{\tabcolsep}{4pt}
\begin{tabular}{@{}>{\raggedright\arraybackslash}p{.18\linewidth}>{\raggedright\arraybackslash}p{.38\linewidth}>{\raggedright\arraybackslash}p{.38\linewidth}@{}}
\toprule
Operation & Principal selection and guards & Computation and fallback\\
\midrule
Certified band (score or trace) & $\min(m,n)\ge512$, near-diagonal length ratio, similarity screen, half-integer difference bounds and certified area budget; uniform terminal gaps globally & Certified region in byte or signed-word loss arithmetic; scalar within-band DP if smaller; dense path if band is unsuitable\\[3pt]
Global score & Uniform end gaps; $m\ge L$, $n\ge 2L$; checked half-integer byte-difference bounds & Shifted or original byte differences, score reduction only; scalar Gotoh when ineligible\\[3pt]
Global trace & Same narrow difference conditions; checkpoints when $mn\ge262{,}144$, $m\ge8L$, $n\ge512$ & Lazy strip checkpoints, five-bit (AVX2 for $mn\ge2^{23}$ eager traces) or byte masks; guarded 16/32-bit or binary64 kernels, then original recurrence\\[3pt]
Local score & Half-integer grid and $m,n\ge W$; byte path if both $\ge2W$, bounded entries and low predicted saturation & Striped byte, then word, rebased or wider integer/float, then general scorer\\[3pt]
Local trace & Same eligibility with checked equality tolerance; rectangular checkpoints at $mn\ge32{,}768$ and both lengths $\ge64$ (byte) or $\ge128$ (word) & Exact local endpoint and predecessor replay or earlier narrow trace; checked wide path on saturation and general fallback\\[3pt]
Local batch score & Prepared ASCII matrix ($\le32$ symbols), compatible symmetric affine costs, representable integral or half-integral grid & Inter-sequence biased bytes or checked nonnegative bytes; regrouped word retries or selective continuation; sparse striped and general score routines\\[3pt]
Global batch score & Same preparation, uniform terminal gaps, signed-byte combined-candidate bounds; at least eight targets for prepared global fast path & Inter-sequence global shifted differences; unsuitable groups or schemes use the individual global scorer\\
\bottomrule
\end{tabular}
\end{table}

For the individual byte-difference and certified-band paths, the dispatcher checks the entire substitution matrix (at most 256 symbols), scaled gap costs, and the arithmetic bounds derived below. Biopython's floating-point traceback uses a tolerance $\epsilon$ for equality \citep{biopython2026docs}. Distinct integral and half-integral scores are separated by at least $0.5$. For these paths the accumulated magnitude test is $H=d(m+n+8)<2^{31}/8$ with $d$ the largest absolute scaled scoring value, $0<\epsilon\le0.25$, and $\epsilon>\epsilon_{\mathrm{mach}}(H/2+1)$, where $\epsilon_{\mathrm{mach}}$ denotes binary64 machine epsilon. The local absolute-score trace kernels apply their corresponding magnitude-dependent tolerance guards. These checks allow exact integer comparisons to reproduce the supported floating-point choices. Signed negative zero, unrepresentable values, incompatible gap orders and unsupported scoring settings use general routines. The actual dispatch thresholds are implementation choices, and the storage, saturation and eligibility limitations are discussed in Appendix~\ref{sec:reproducibility}.

\subsection{Single-pair alignment and traceback}
\label{sec:single-pair}
\subsubsection{Maximum-state recurrence}
Let $a=a_1\ldots a_m$ and $b=b_1\ldots b_n$ be the target and query. For cell $(i,j)$ let $s(i,j)$ denote the substitution score of $a_i$ and $b_j$. Throughout the global derivation we use signed gap scores $o_a,e_a,o_b,e_b$, with $o_a$ and $e_a$ the insertion opening and extension scores (gap in $a$, consume $b$) and $o_b,e_b$ their deletion counterparts (gap in $b$, consume $a$). Gap scores are independent of position and satisfy $o_a\le e_a\le0$, $o_b\le e_b\le0$. A length-$k$ insertion contributes $o_a+(k-1)e_a$ and likewise for deletion. The three states $M,\Ivert,\Ihoriz$ end with a substitution, a deletion or an insertion, respectively. We write $S(i,j)=\max\{M(i,j),\Ivert(i,j),\Ihoriz(i,j)\}$.

The original affine recurrence takes the maximum of opening from either of the two nonextending states and extension from the same gap state. For example, the deletion recurrence is
\begin{equation}
\Ivert(i,j)=\max\{M(i-1,j)+o_b,\Ihoriz(i-1,j)+o_b,\Ivert(i-1,j)+e_b\}.
\end{equation}
Because $o_b\le e_b$, a term $\Ivert(i-1,j)+o_b$ is bounded by its extension. Including it in the maximum leaves the score invariant. The same observation applies to insertions. Thus Equation~\eqref{eq:states} follows by taking the maximum over the three states.
Unreachable states on the axes have value $-\infty$ in the mathematical recurrence. The global optimal score is $S(m,n)$. Appendix~\ref{sec:masks} describes how to discard the added, redundant opening predecessor while preserving all actual ties.

\subsubsection{Signed-byte differences}
\label{sec:diff}
Use the following first differences and outgoing gap potentials at a cell:
\begin{align*}
u(i,j)&=S(i,j)-S(i-1,j), & v(i,j)&=S(i,j)-S(i,j-1),\\
x(i,j)&=\Ivert(i+1,j)-S(i,j), & y(i,j)&=\Ihoriz(i,j+1)-S(i,j).
\end{align*}
For compactness a subscript $\up$, $\leftcell$ or $\diag$ denotes the cell $(i-1,j)$, $(i,j-1)$ or $(i-1,j-1)$. Subtracting $S_{\diag}$ from each candidate at $(i,j)$ gives $p=v_{\up}+x_{\up}$, $q=u_{\leftcell}+y_{\leftcell}$ and $z=\max(s,p,q)$, where $z=S(i,j)-S_{\diag}$. Subtracting the relevant neighboring scores then gives the recurrence in Equation~\eqref{eq:diff}.
The bounds on these differences depend on the scoring parameters, while absolute scores can accumulate over many residues. The final score is recovered by summing the horizontal differences along the last row:
\begin{equation}
 S(m,n)=S(m,0)+\sum_{j=1}^{n}v(m,j).
\label{eq:score}
\end{equation}
The boundary differences are the respective opening score at the first position and extension scores thereafter. For example, $v(0,1)=o_a$, $v(0,j)=e_a$ for $j>1$, and $x(0,j)=o_b$ when $j>0$. The kernel restores the corresponding boundary values as lanes enter the valid domain.

\begin{proof}[Proof of Proposition~\ref{prop:bounds}]
Append a deletion to an alignment attaining $S(i-1,j)$. If it extends a deletion, its incremental score is $e_b\ge o_b$ and otherwise it is $o_b$. This proves the lower bound on $u$. Take an optimal alignment for $S(i,j)$ and remove the last consumed target residue. If the residue lies in a deletion run, removing it weakly increases the score. Any gap-run merge is also nondecreasing because opening is no more favorable than extension. If the residue occurs in a substitution, change that step into an insertion and delete the target residue from the input. The change removes a substitution worth at most $h$ and adds an insertion worth at least $o_a$. This constructs an alignment for the reduced input of score at least $S(i,j)-h+o_a$. It follows that $S(i,j)-S(i-1,j)\le h-o_a$. The other axis is symmetric. Finally, $x=\max\{o_b,\Ivert-S+e_b\}$ and $\Ivert\le S$, proving $o_b\le x\le e_b$. The argument for $y$ is symmetric.
\end{proof}

For a half-integer grid, the implementation doubles all input scores so that half-integers, including the common $-0.5$ extension score, are exactly representable. Equations~\eqref{eq:states}--\eqref{eq:bounds} then operate on scaled integers. The dispatcher requires all four scaled gap scores in $[-127,0]$, the substitution scores in $[-127,127]$, $o_a+o_b\ge-128$, and $h-o_a,h-o_b\le127$. The $h$ used by the dispatcher takes the maximum over the entire supplied matrix, so these conditions are sufficient for every possible input pair. By Equation~\eqref{eq:bounds}, the intermediate sums $p$ and $q$ remain in the signed-byte range, as do $z$, $u$ and $v$. The negative differences $p-z$ and $q-z$, plus extension scores, use signed saturation at $-128$. A negative candidate clipped to $-128$ cannot equal or exceed its opening score, which is strictly greater than $-128$. Therefore saturation of these candidates preserves maxima and equality decisions. Absolute-score recovery uses a wider integer sum.

\subsubsection{Translating out the extension scores}
\label{sec:shift}
A change of coordinates removes the two extension additions from the inner loop. In scaled units define
\begin{equation}
 U=u-e_b,\quad V=v-e_a,\quad X=x-e_b,\quad Y=y-e_a,
 \qquad Z=z-e_a-e_b.
\end{equation}
Writing $P=p-e_a-e_b$ and $Q=q-e_a-e_b$ gives
\begin{equation}
\begin{aligned}
 P&=V_{\up}+X_{\up}, & Q&=U_{\leftcell}+Y_{\leftcell},\\
 Z&=\max\{s-e_a-e_b,P,Q\},\\
 U&=Z-V_{\up}, & V&=Z-U_{\leftcell},\\
 X&=\max\{o_b-e_b,P-Z\}, & Y&=\max\{o_a-e_a,Q-Z\}.
\end{aligned}
\label{eq:shift}
\end{equation}
All pairwise comparisons within a maximum are invariant under its common translation. The profile stores $s-e_a-e_b$ and the opening scores and boundaries are translated before the first vector update. The sum in Equation~\eqref{eq:score} becomes $S(m,0)+\sum_j V(m,j)+ne_a$ in scaled units. The shifted recurrence remains eligible when $h-o_a-e_b\le127$ and $h-o_b-e_a\le127$, in addition to the original bounds. Indeed, $X\in[o_b-e_b,0]$ and $Y\in[o_a-e_a,0]$. The translated intermediate sums and score profile fit signed bytes by the additional conditions and $o_a\le e_a$, $o_b\le e_b$. If the shifted conditions fail but the original bounds hold, the unshifted byte recurrence is available.

\subsubsection{Anti-diagonal strips and profile construction}
\label{sec:strip}
The C implementation processes a strip of $L$ target rows against the query. Each vector contains the cells on an anti-diagonal of that strip, one cell per row. After an update, its $v,x$ components are shifted across lanes to provide the upper neighbors of the next diagonal, taking a new value at the top boundary from the previous strip. The $u,y$ components represent the left neighbors directly. The diagonal score baseline is absent from the difference recurrence, so the updated vector depends on the immediately preceding vector and the supplied boundary. Bottom-lane values of $v$ and $x$ are collected in vectors and written to the boundary rows for the next strip. AVX2 uses 32 signed-byte lanes. A compatible AVX backend uses 16 lanes in 128-bit integer vectors. Both use vectorized transposition of 16 successive profile columns per tile of profile loads to avoid per-cell scalar substitutions. The profile is precomputed for symbols present in the target, querying the substitution-matrix row against the query sequence. A padded final strip and trailing diagonals permit fixed-width vector updates. Padding is excluded from the logical alignment and from traceback.

In score-only mode two boundary rows suffice between strips, and the kernel omits all predecessor mask generation and trace storage. The result is recovered by summing the last-row differences as in Equation~\eqref{eq:score}. For a fixed alphabet, boundary and profile storage are linear in the query length. Filling the dense logical grid costs $O(mn)$. Configurations outside the guarded byte-difference score path use the original global scorer.

\subsubsection{Exact predecessor masks and five-bit codes}
\label{sec:masks}
A path entering a substitution at $(i,j)$ may come from any optimal state at $(i-1,j-1)$. A gap at $(i+1,j)$ may come from a nonextending state at $(i,j)$ by opening or from the deletion state by extension. The comparisons in the maximum-state recurrence supply the information in these transitions.

For every logical cell store a three-bit mask $E\subseteq\{M,\Ivert,\Ihoriz\}$ of states attaining $S$ and a pair of two-bit masks $C_x,C_y$ of the candidates attaining each outgoing gap maximum. These masks are three-way and two-way equality tests in the recurrence respectively. They require seven bits in total. Prior affine-gap path graphs also admit seven-bit representations \citep{altschul1986optimal,myers1988optimal}. To reconstruct the incoming deletion predecessors of a cell, consult the above neighbor's $C_x$ and $E$. If the opening bit is set, include all states in $E\setminus\{\Ivert\}$. If the extension bit is set, include $\Ivert$. In particular, equality of $o_b$ and $e_b$ can cause the redundant opening candidate added in Equation~\eqref{eq:states} to be marked. Intersecting the opening predecessors with the nonextending states removes the redundant self-edge. The insertion decoder is symmetric. The final-state mask determines where the iterator may start, and the boundary masks are synthesized from the original global gap convention. As a result, the reconstructed predecessor sets coincide with those of the three-state recurrence, even for a tie involving both an opening and an extension. The path generator retains its established ordering when choosing from these sets.

Five bits suffice for a lossless representation of these exact masks. Prior compact traceback designs include two-piece encodings for restricted transition structures \citep{wu2021traceback}; here the representation must retain every tied predecessor allowed by the library. Whenever $\Ivert\in E$, its outgoing extension attains $S+e_b$ and is always an optimum for the outgoing gap. Opening attains the same score precisely when $o_b=e_b$. Thus $C_x$ is determined by the global scoring configuration whenever the deletion is optimal, and there is a symmetric implication for $C_y$. The remaining possibilities are enumerated in Table~\ref{tab:codes}. At most 23 configurations need be encoded. The packed representation assigns codes for the three categories and decodes the omitted bits through a 32-entry lookup table associated with the path generator. Eight consecutive codes occupy five bytes. The implementation combines small integer multiply-add and shuffle instructions to construct the packed words. Aligned streaming stores transfer completed tiles for sufficiently large matrices, reducing write allocation traffic. The code also includes a bit-plane variant for comparative experiments.

\begin{table}[tb]
\centering
\caption{Upper bound on distinct traceback-code configurations for uniform gaps. Each unknown gap-choice mask has three possible nonempty subsets.}
\label{tab:codes}
\begin{tabular}{lcc}
\toprule
States attaining $S$ & Masks retained & Count\\
\midrule
$M$ alone & $C_x,C_y$ & $3\cdot3=9$\\
Exactly one gap, with or without $M$ & Other gap choice & $2\cdot2\cdot3=12$\\
Both gaps, with or without $M$ & None & $2$\\
\midrule
Total & & $23$\\
\bottomrule
\end{tabular}
\end{table}

\subsubsection{Sparse checkpoints and on-demand traceback}
\label{sec:checkpoint}
A five-bit trace still materializes a code for each cell. When retrieving the first optimum, the path usually traverses only a small part of this matrix. The checkpoint variant executes the same recurrence and replaces the dense trace with enough state to reconstruct a requested block of anti-diagonals. Figure~\ref{fig:checkpoint} illustrates the layout. At the start of every $B$ anti-diagonals of each strip it records the four current difference vectors. It also retains that strip's incoming boundary rows $v,x$ (or $V,X$). Boundary rows are populated directly by the preceding strip. With trace reuse enabled, a released checkpoint slab between 256 KiB and 128 MiB can be retained by its aligner through the existing lease mechanism. The path generator owns the encoded target symbols, substitution profile, gap configuration and checkpoints independently of the calling aligner. This permits later access even when the aligner's scoring attributes or the caller's original mutable arrays have changed, or the aligner has been destroyed.

Assuming the checker has selected a representable scoring regime, deterministic replay of Equation~\eqref{eq:diff} or Equation~\eqref{eq:shift} restores the exact difference values in the tile. The replay uses the same vector-update and boundary-restoration routines as the original pass. A replayed tile therefore reconstructs the identical seven-bit traceback mask at every requested logical cell. The lookup interface makes these cells available to Biopython's path-generation order. A forward pass only needs to record a state at tile boundaries. The backward pass reconstructs a prefix of the tile up to the first requested diagonal rounded to the profile-block boundary. Four reusable small tile buffers handle the first path and neighboring queries, allowing immediate access to a cell and its predecessors. A bounded optional per-strip cache helps subsequent path enumeration reuse nearby tiles. Path counting traverses row order, so two temporary reconstructed strip buffers reuse masks across consecutive rows. The pointwise reconstruction invariant applies equally to either operation.

Equation~\eqref{eq:compact-records} gives the finite-grid storage of checkpoint records. Its first term retains two padded rows per strip, while each of the $\lceil D/B\rceil$ tiles records four $L$-byte vectors. The initial scratch tile cache is $4LB$ bytes. The encoded input, profile and current path add storage linear in sequence lengths for fixed alphabet size. For large matrices the record density approaches $2/L+4/B$ bytes per logical cell. For example, at $L=32$ and $B=64$ this is $0.125$ bytes per cell, compared with $0.625$ for five-bit codes and one byte for a byte trace, subject to padding and allocations. The exact allocation size and peak usage can be higher than these densities.

The forward stage still evaluates every cell. A single traceback path is monotone in the input coordinates and touches only the tiles intersecting that path and its predecessor queries. Each uncached predecessor lookup reconstructs at most $B$ anti-diagonal updates, each comprising $L$ slots, subject to the fixed profile-block rounding. Since a path is monotone and has at most $m+n$ transitions, and each step makes a constant number of predecessor queries, one path requires at most $O((m+n)LB)$ additional scalar slots even if every lookup misses the cache. The actual replay cost decreases when several requests share a reconstructed tile. Counting all possible paths entails restoring every strip and visiting all logical cells. Enumerating many alternative paths may revisit tiles, trading additional computation for memory savings. The checkpoint representation therefore reduces the coefficient of quadratic retained storage for fixed $B$ and $L$. The forward stage retains its quadratic worst-case work.

%% file: sections/3_local_and_batch.tex
\subsubsection{Striped local scores and rectangular traceback checkpoints}
\label{sec:local-rect}
\paragraph{Local score recurrence.} Equation~\eqref{eq:local-potential} defines the local maximum and pre-opening potentials. The actual outgoing vertical gap score, clamped at zero, is $\max(0,P-o)$, with $\max(0,Q-o)$ for the horizontal gap. Subtracting $o$ from each potential and clamping at zero recovers the maximum of zero, a new gap opened from $H$, and an extended incoming gap. Because nonpositive gap increments cannot increase an earlier optimum, the maximum of $H$ over the matrix equals the maximum of zero and all match candidates. The striped kernels evaluate this objective and recover carried gaps with checked prefix or lazy corrections.

\paragraph{Narrow arithmetic and rebasing.} For integral scores or half-integral scores scaled by two, biased signed bytes represent nonnegative scores $r$ as $r-128$, and signed words represent them as $r-32768$. Saturated addition and subtraction implement the local zero floor. A top marker of 255 or 65,535 triggers recomputation in wider precision. Feasible ungapped prefixes and sequence sampling can predict byte saturation, and a narrow lower-bound band detects certain word overflows on long related inputs.

The rebased wide kernel represents a tile score $r$ in doubled units by $r-O-32768$, with origin $O=\max(0,8192\lfloor(r_0-32768)/8192\rfloor)$ for an incoming reference score $r_0$. For tile widths of at most 128 anti-diagonals, the checked difference grid bounds the excursion from $r_0$ by $127(128+32+6)=21082$, which fits the resulting signed-word window. For $r_0\ge32768$, the translated reference $r_0-O$ lies in $[32768,40959]$, leaving at least 24,576 units on either side. For smaller $r_0$, the local zero floor supplies the lower bound. Translation adjusts every recurrence state and endpoint comparison together. Storing the absolute reference and boundary differences permits exact replay. If a representation check fails, the remaining eligible wider paths use 32-bit integers on AVX2 or exactly representable binary32 integers on AVX, followed by the upstream scalar recurrence.

The score and horizontal-gap working vectors share an in-place interleaved layout, avoiding a third alternating score vector because each preceding score vector is loaded before being overwritten. Vector shuffles prepare small-alphabet substitution profiles. Appropriate score-only rectangles can be transposed with the substitution matrix axes and gap directions exchanged to preserve asymmetric scoring.

\paragraph{Rectangular checkpoint storage.} A striped forward pass records exact boundaries for rectangular replay. Let $L$ be the SIMD lane count, $R=\lceil m/L\rceil$ the row-segment length, $T=\lceil n/32\rceil$ the number of 32-column tiles, and $b$ the score width in bytes. Each lane covers a contiguous row segment. At the left of each tile the pass retains the score and outgoing horizontal gap for all rows. For each column it retains the score and outgoing vertical gap at each segment boundary. Each tile records the maximum match candidate for each lane, which restricts the search for the first local endpoint and any ties. The retained checkpoint bytes are
\begin{equation}
 b\big[2LRT+2L(n+1)+LT\big].
 \label{eq:local-records}
\end{equation}
The substitution profile and four small replay tiles supplement these records.

\paragraph{Endpoint discovery and traceback.} Reconstruction starts from a requested tile's top and left boundaries, using SIMD horizontal prefix maxima to recover the affine gap chain and equality tests to regenerate predecessor masks. Exact match candidates resolve the row-major endpoint order and multiplicity, excluding padded cells. A unique endpoint follows predecessor choices through the checkpoint interface. Multiple endpoints trigger exact reachability materialization, which can require a dense trace and quadratic storage. Path counting reconstructs two adjacent row segments, and iteration chooses ties in the original order. Each outstanding alignment holds an independent memory lease, allowing compatible released records, profiles and scratch data to share a reusable allocation. This organization enables the first path to be retrieved without full trace materialization in the unique-endpoint case.

\subsubsection{Certified bands and nonnegative losses}
\label{sec:band}
Score-bounded pruning is an established way of accelerating exact alignments \citep{spouge1991fast,sandes2018pruning}. For two sequences, define $A_i$ and $B_j$ as prefix sums of nonnegative row and column maxima of the substitution matrix for the actual residues. Assume nonpositive gap scores. Equation~\eqref{eq:certificate} bounds any alignment passing through $(i,j)$.
Each substitution consumes one residue of each sequence, whose contribution is bounded by the respective maximum. Gaps cannot increase the score. Splitting a path at the cell therefore bounds its two portions independently. A feasible alignment of score $F$ gives a lower bound on the optimum. Every cell with $C_{ij}<F$ can be removed without discarding any optimal path, and equality retains all possible ties. Expanding the minimum in Equation~\eqref{eq:certificate} gives the row interval $A_i+F-A_m\le B_j\le A_i+B_n-F$, assuming $F\le\min(A_m,B_n)$. Monotonicity of $A,B$ permits a linear scan for these boundaries. For global alignment a further bound deducts the affine cost of compulsory gap symbols: if $\delta=n-m$, $d=j-i$ and $k$ is the distance of $d$ from the interval between $0$ and $\delta$, a path through the cell contains at least $\max(\delta,0)+k$ insertions and $\max(-\delta,0)+k$ deletions. Charging at least one opening per nonempty gap type yields a safe penalty bound even if a gap spans the split. If the feasible score meets the upper bound, a scoring call can return it immediately.

A loss representation makes the certified region suitable for narrow arithmetic. For any state with score $S(i,j)$ define its normalized loss $\ell=A_i-S(i,j)$. Substitutions add the nonnegative difference between the current row maximum and the substitution score, deletions add that maximum plus their gap cost, and insertions add their gap cost. Local restart at row $i$ has loss $A_i$. Every transition along an optimal path has nonnegative loss increment. At its endpoint, the path's score is at least $F$, so its loss is at most $A_m-F$. Hence no state clipped to a larger sentinel can participate in an optimum. If $A_m-F<255$, unsigned byte saturation at 255 is safe, regardless of how large the absolute optimal score is. A wider word-loss recurrence uses an analogous sentinel. SIMD min-plus prefix scans compute affine horizontal-gap candidates within the certified row intervals, and exact masks retain every tied predecessor. The dispatcher checks scoring eligibility, sequence samples, the certified area and work budgets before choosing this route. Both lengths must be at least 512 and their difference at most one eighth of the shorter length plus 16. Except for identical inputs, eight short exact-match samples screen related sequences. At lengths below 1024, seven eight-residue matches are required; between 1024 and 2047, six four-residue matches are required; at longer lengths, five four-residue matches are required. The area budget depends on the mode, requested output, SIMD width and precision. These profitability tests only select candidate cases for the subsequent certificate. Unprofitable or ineligible cases use the dense implementation. This certificate is independent of the quality of the feasible starting alignment, which only determines its ability to exclude cells.

\subsubsection{Direct sequence identity calculation}
\label{sec:counts}
Given a first optimal path, SI is calculated as the number of identical residue-pair columns divided by the number of alignment columns, including gap columns. Biopython's general counting method is \code{Alignment.counts()}. It accepts diverse sequence and scoring configurations. The specialized C counter for two ASCII sequences with increasing native integer coordinates walks the existing coordinate rows and character arrays directly. For a paired-residue segment it compares corresponding bytes to count matches and mismatches, and for a gap segment it increments the established gap fields. It validates coordinates and handles local offsets and terminal gaps under the ordinary counting contract. Other sequence types, coordinate directions, scoring options and unsupported layouts use the general counter. The path comes from the Biopython-compatible exact alignment iterator. Cost grows with traversed residues and segments, which can be appreciable when the DP stage has been accelerated.

\subsection{Inter-sequence batch scoring}
\subsubsection{Inter-sequence SIMD through a prepared score interface}
\label{sec:batch}
The RapidAffine method \code{prepare\_score\_targets} creates an immutable encoded collection and target substitution profile. A call to \code{score\_many(query, targets)} accepts this object or a sequence iterable and returns the optimal scores as a NumPy array in the original target order. The profile is reusable across queries and stores the substitution alphabet, matrix identity and scaling information. The wrapper checks that the current scoring scheme is compatible before using it. The fast path releases the Python global interpreter lock. It supports eligible local and uniform global affine scoring with symmetric gap costs, a small ASCII substitution alphabet, and integral or half-integral scores after exact scaling. It requires integer costs $0\le e\le o\le127$ and substitution entries in $[-127,127]$ in the chosen units. Global differences require additional bounds given below. Individual \code{score()} calls handle unsupported settings, strands, encodings, empty or sparse collections and numerical ranges as needed.

Let $L_q$ and $L_t$ denote the query length and the length of a prepared target in one SIMD lane. The batch grid has query rows $r=1,\ldots,L_q$ and target columns $c=1,\ldots,L_t$. Following the argument order of \code{score(query, target)}, the substitution score $s$ at $(r,c)$ is indexed by the query residue followed by the target residue, preserving asymmetric matrix entries. Each vector processes 32 independent target matrices on AVX2, or 16 on AVX. At a fixed query residue the profile supplies the substitution scores for the next target positions in each lane. Independent matrices eliminate the cross-lane affine carries of intra-sequence striped execution. For regular groups the local kernel retains four successive query rows in registers while evaluating a 32-column tile. Boundary arrays retain the states needed by the next tile, and the time spent moving rows is amortized over this register block. Prepared profiles are shared across queries. Sorting targets by length reduces padded columns. For heterogeneous lengths, within bounded windows a longest-first assignment to the least-loaded lane can place several targets consecutively in one lane. The state and running maximum reset at every target boundary. A 32-position sketch groups related sequences inside equal-length windows, preferentially forming full groups. A feasible ungapped score checks whether likely high-scoring groups should use word arithmetic directly. These scheduling choices alter only the execution order, and every final score is scattered to its input position. Sparse groups can call the individual striped kernel with existing raw SIMD work buffers.

\subsubsection{Shifted global batch recurrence}
\label{sec:global-batch}
Global scoring has no zero floor, so signed-byte differences avoid dependence on the final score magnitude. Apply Equation~\eqref{eq:shift} in the batch grid coordinates $(r,c)$, with the subscripts $\up$ and $\leftcell$ selecting the preceding query row and target column. With symmetric costs $o=-o_a=-o_b$ and $e=-e_a=-e_b$, combine the shifted gap and neighboring differences $K_x=V+X$ and $K_y=U+Y$ to obtain Equation~\eqref{eq:batch-global} on the batch grid.
For example, $X=\max(e-o,(K_x)_{\up}-Z)$, so adding $V=Z-U_{\leftcell}$ gives the update in Equation~\eqref{eq:batch-global} for $K_x$. The analogous substitution gives the update for $K_y$. This combines the updates of shifted differences and gap potentials, allowing a shared opening addition. The bounds of Proposition~\ref{prop:bounds} imply $e-o\le U,V\le h+o+e$, $e-o\le X,Y\le0$ and $2(e-o)\le K_x,K_y\le h+o+e$. The dispatcher demands $2(e-o)\ge-128$ and $h+o+e\le127$, in addition to the representability of all scaled scores and gap costs. The shifted substitution profile also fits because $s+2e\le h+o+e$. If the shared opening sum clips below $-128$, it cannot exceed either incoming candidate, whose bounds are already satisfied. The remaining results fit signed bytes. This achieves exact scoring with bounded differences even for large negative and positive global optima.

Every lane starts with the actual global boundary scores. On recycling, its left states, initial boundary and accumulated score are reset. The score at the lane's final cell is recovered in wider integers as
\begin{equation}
 -o-e(L_q-1)+\sum_{c=1}^{L_t} V(L_q,c)-eL_t.
\end{equation}
Scale-two integer units are converted back to the supplied half-integer score grid. A prepared profile with a compatible but changed extension can be translated in private scratch memory. The original profile remains immutable.

\subsubsection{Local saturation, selective continuation and checked byte arithmetic}
\label{sec:continuation}
Local score batches evaluate Equation~\eqref{eq:local-potential} in the same batch grid coordinates $(r,c)$. Encoding nonnegative scores $\rho$ by $\rho-128$ allows signed saturated arithmetic and comparisons to cover $0$--$255$ while implementing the zero floor. A lane maximum of 255 marks the lane for exact recomputation with words, and saturation at 65,535 triggers the general wider scorer. When a feasible ungapped result reaches the minimum of the two substitution-prefix bounds, its optimum is certified without a second dynamic program. Complete high-scoring groups can bypass byte arithmetic if at least three quarters of their feasible ungapped scores reach the byte limit. Word execution widens the existing byte profile in its two halves. Underfilled retries can use the striped single-pair kernel, avoiding a mostly empty inter-sequence group.

For scoring grids prone to saturation, recomputing the entire alignment is avoidable. At the left boundary of each 32-column tile, potentially saturating lanes retain exact $H$ and horizontal-gap potential values for every query row and the running maximum. When a lane first reaches the limit, its last exact boundary and target offset define a continuation. By induction on the remaining cells, the wider computation starting from that boundary equals a fresh wider computation. The final score is the maximum of the prefix optimum and the suffix optimum. No partially saturated region is used as the initial state. Retries are grouped by remaining length; sparse groups execute a striped word suffix seeded by the saved state. A word overflow reverts to the general exact scorer. Larger, susceptible collections can dynamically reuse finished or saturated lanes and build the next profile tile at their respective offsets. Resetting incoming states and updating result indices maintains independence of the matrices. Conservative dispatch considers the score bounds, size and observed saturation. The global batch recurrence maintains the bounded difference range throughout its evaluation.

For the common integer protein grid (24 symbols, opening 10, extension 1, maximum substitution score at most 11), the final fixed-group kernel uses a different checked local byte encoding. Scores and gap potentials are held directly in $[0,127]$, with ordinary signed-byte addition and subtraction and unsigned saturating subtraction for gap opening. When $P,Q,H\ge0$, gap extension by one cannot underflow a signed byte. A negative substitution also cannot wrap below $-128$. A positive substitution wraps only when its incoming score is at least $128-11=117$. That incoming score is bounded by a preceding match maximum, so the lane's running maximum has already reached the conservative retry threshold of 117 before the first possible erroneous operation. The running maximum cannot decrease. Consequently every returned lane below 117 is exact. An uncertain lane is recomputed with full-range saturated bytes, then with wider precision if necessary. Sparse retries use the individual striped scorer; denser groups reuse their prepared profiles. A group can stop its speculative pass once every lane has reached the threshold. This avoids saturated arithmetic in the dominant low-score fixed-group loop while establishing the same exact result on the checked score grid.

%% file: sections/4_experiments.tex
\section{Complete experimental design and results}
\label{sec:experiments}
This appendix specifies the experimental inputs and complete measurement grids underlying Section~\ref{sec:main-experiments}. Appendix~\ref{app:stages} provides the additional scalar-reference and iterator comparisons. Main throughput tables round to one decimal place; the detailed tables retain the reported measurement precision and use ratios from unrounded rates.

\subsection{Experimental design and exactness}
\label{sec:cartesian}
\paragraph{Hardware and workload.} Experiments run on a Ryzen Threadripper PRO 5995WX (64 cores, 128 hardware threads, AVX2) and a PowerEdge with two Xeon E5-2697 v2 CPUs (24 cores, 48 hardware threads, AVX without AVX2). The extension uses GCC 13.3.0 and \code{-O3}. Both systems run pinned workers, one thread per physical core before enabling the second SMT sibling. Their Python versions are 3.12.7 and 3.14.9, respectively.

Two types of inputs exercise distinct alignment characteristics. The independent-pair workload repeatedly calculates 64 deterministic target-query pairs per nominal length. Targets use uniform amino acid sampling with seed $2026+m$; each query copies target residues with probability 0.7 (or the other specified parameter), otherwise drawing independent residues, and receives three short insertion/deletion events. The full-product workload evaluates every pair in the input collections given in Table~\ref{tab:datasets}, including self pairs on the Human corpus. Fixed-length related targets and queries are generated separately from 32 random families with seed 30416 and copying probability 0.85; most pairs in their full products belong to different families. Unrelated random proteins use seed 30417. The Human collection uses 316 reviewed UniProtKB/Swiss-Prot human proteins from six length windows \citep{uniprot2025knowledgebase}, filtered to entire sequences with the 20 standard amino acids. Appendix~\ref{sec:real} records the exact sampling date, release and provenance, and the ancillary data contain the lists and FASTA files. Every performance benchmark uses BLOSUM62 \citep{henikoff1992amino}; opening is $-10$ and extension is $-1$ or $-0.5$, as stated. Both grids are exactly representable by the integer kernels.

\begin{table}[htbp]
\centering\small
\caption{Complete Cartesian datasets. Each product contains all query-target combinations, with no symmetry reduction. The numeric part of each synthetic corpus name denotes its sequence length in residues; Human has variable lengths.}
\label{tab:datasets}
\begin{tabular}{lrrrl}
\toprule
Corpus & Queries & Targets & Pairs & Contents\\
\midrule
1024 & 768 & 768 & 589,824 & 32 synthetic families\\
1024-large & 2,048 & 2,048 & 4,194,304 & 32 synthetic families\\
1024-sustained & 4,096 & 4,096 & 16,777,216 & 32 synthetic families\\
4096 & 256 & 256 & 65,536 & 32 synthetic families\\
Unrelated 1024 & 768 & 768 & 589,824 & Independent random sequences\\
Human & 316 & 316 & 99,856 & Reviewed human proteins\\
\bottomrule
\end{tabular}
\end{table}

\paragraph{Operations and metrics.} We distinguish the numerical optimum, first complete optimal path, and first path plus sequence identity (SI). The score-only operation invokes \code{score()} or the prepared \code{score\_many} interface. First-path retrieval uses \code{align()} and selects its first optimum. The SI calculation additionally invokes \code{counts()} and divides identities by the number of alignment columns including gaps. The full Cartesian score timing includes target profile preparation and all scores in input order. In repeated-pair experiments a warmed-up group of pinned processes runs until a common deadline (normally 2--3 s), and throughput is computed through the last worker's completion. Fixed products have a fixed work count. We report effective GCUPS, $10^{-9}\sum_k m_kn_k/T$, where $T$ is elapsed wall time. The numerator counts logical full matrices once, so it is comparable across different layouts and includes no additional cells for padding, replay and repeated passes. Certificates may exclude cells entirely. We separately report pairs/s, retained allocation and executed-slot fractions where measured. The raw data include repeat counts, CPU equivalents and score checksums.

\paragraph{Comparators.} The pristine upstream Biopython extension and the Biopython 1.89 release wheel provide single-pair references. The native Parasail C harness is the primary external CPU baseline. It uses pinned pthreads, cached query profiles and checked wider fallback, with profile preparation timed within full Cartesian runs. Earlier independent-pair screens also evaluate the Python binding and precomputed query profiles. For each matching workload, operation, scoring grid and worker count, we select the fastest verified native Parasail rate across scan, striped, diagonal and SSW routines and repeat series. Taking the maximum of earlier and contemporary rates favors the baseline. The fastest same-host rechecks of the three headline integer baselines differ from the selected maxima by less than 1\%, and the sustained half-integer recheck raises the Parasail baseline from 486.24 to 494.85 GCUPS. Accepted results match score checksums; path comparisons independently verify valid paths. In the full-product MMseqs2 comparison, a fake prefilter admits every pair, the BLOSUM62 standard-amino-acid matrix and integer gaps are matched, bias correction/realignment are disabled, and every hit is retained. Its score mode additionally produces endpoint records, while the traceback mode retains backtraces and SI. Its time includes startup, sorting and database output. Hence it is a full-product engineering reference with a distinct output contract. A deterministic $12\times12$ sample including the longest sequence verifies its scoring and printed identities. The scope and comparison limitations are discussed in Appendix~\ref{sec:reproducibility}.

\paragraph{Exactness.} RapidAffine on AVX2 and the Xeon AVX-only build match all 20,600 cases against pristine Biopython, including score-only values, exact first-path coordinates, tied path enumeration and counts. The 20,000 short cases cover lengths 1--40, protein, nucleotide, Unicode and custom scoring matrices, epsilon, asymmetry and terminal gaps. They compare the count of optima and the first 16 paths, or all paths when at most 64. The 600 longer global cases reach length 2048 and compare the first four paths. Every checked path compares coordinate hashes and identity, mismatch, gap and aligned-position counts. Both builds also match 5,000 direct-versus-general counts cases (including matching exceptions). All four AVX2/AVX builds pass the full five-module suite of 167 alignment unit tests, including counting, mapping and formatting. The runtime AVX2, forced AVX, standalone AVX and Xeon AVX-only builds each pass 24,119 exact batch-versus-individual scores, covering compatible and fallback schemes, variable lengths, profile reuse, both modes and score grids, recycling, saturation boundaries and continuation. Earlier targeted arithmetic, tie masks, trace leases and checkpoint tests appear in Table~\ref{tab:validation}. The results validate the interfaces on the tested inputs, including paths selected by the guards.

\FloatBarrier
\subsection{What throughput is achieved for alignment retrieval and SI?}
\label{sec:trace-si}
Table~\ref{tab:trace-si} reports the full Cartesian path-and-identity grid. For 1024-large at 128 workers, contemporary Parasail scan-saturated rechecks reach 312.83 and 312.06 GCUPS; the earlier rate of 315.21 defines the comparator. The AVX-only Xeon benefits on both 1024 and Human. Score checksums match exactly, and SI sums agree with the Biopython reference within the recorded validation tolerance.

Appendix~\ref{sec:ablations} examines the same-source checkpoint control for long global alignments alongside the allocation measurements. Appendix~\ref{sec:independent-baselines} reports independent-pair comparisons with the Biopython 1.89 release and Parasail across sequence lengths.

\begin{table}[htbp]
\centering\small
\caption{Cartesian local first optimal path plus SI, effective GCUPS, integer affine grid. RapidAffine is the median of three complete product runs. Parasail is the strongest valid measured rate for the matched operation. MMseqs2 is the strongest archived complete-backtrace observation and includes database output. Ratio is RapidAffine divided by Parasail.}
\label{tab:trace-si}
\setlength{\tabcolsep}{3.5pt}
\input{tables/final-trace-si-rows}
\end{table}

\input{sections/4_batch_results}

%% file: tables/final-trace-si-rows.tex
\begin{tabular}{llrrrrr}
\toprule
Host & Corpus & Workers & RapidAffine & Parasail & MMseqs2 & Ratio\\
\midrule
AMD & 1024-large & 64 & 653.18 & 263.65 & 218.64 & 2.48\\
AMD & 1024-large & 128 & 760.52 & 315.21 & 233.62 & 2.41\\
AMD & 1024 & 64 & 623.78 & 250.56 & 128.73 & 2.49\\
AMD & 1024 & 128 & 726.94 & 298.68 & 127.54 & 2.43\\
AMD & 4096 & 64 & 1,106.10 & 290.40 & 258.85 & 3.81\\
AMD & 4096 & 128 & 1,164.68 & 287.39 & 198.21 & 4.05\\
AMD & Human & 64 & 857.57 & 225.09 & 64.47 & 3.81\\
AMD & Human & 128 & 753.24 & 202.42 & 63.47 & 3.72\\
Xeon & 1024 & 24 & 120.02 & 56.20 & 37.99 & 2.14\\
Xeon & 1024 & 48 & 133.34 & 59.97 & 41.22 & 2.22\\
Xeon & Human & 24 & 152.59 & 81.47 & 23.47 & 1.87\\
Xeon & Human & 48 & 166.50 & 75.14 & 24.05 & 2.22\\
\bottomrule
\end{tabular}

%% file: sections/4_batch_results.tex
\FloatBarrier
\subsection{What throughput is achieved for batch scoring?}
\label{sec:batch-results}
Table~\ref{tab:local-integer} extends the main local scoring comparison to all measured corpora and worker counts, including the AVX-only Xeon. Every accepted run returns the full exact score checksum.

\begin{table}[htbp]
\centering\small
\caption{Integer local \code{score\_many}, effective GCUPS. RapidAffine rates are medians of three runs (two on 1024-sustained) and include preparation. Parasail is the highest valid recorded native score-only rate. MMseqs2 is the highest archived matched full-product score-mode rate, including endpoints and database output. Dashes mark unavailable matched MMseqs2 results. Ratio is RapidAffine divided by Parasail.}
\label{tab:local-integer}
\setlength{\tabcolsep}{3.2pt}
\input{tables/batch-local-integer-rows}
\end{table}

Table~\ref{tab:global-batch} compares the integer grid across fixed and variable lengths and the half-integer grid selected to exercise exact scale doubling. On the sustained integer product, contemporary native 128-worker scan-16 runs reach 410.15 and 408.10 GCUPS, compared with the selected maximum of 413.54. The half-integer experiments span both instruction-set backends and fixed and heterogeneous lengths. The bounded differences fit signed bytes after doubling, and exact checksums agree throughout, including negative global optima.

\begin{table}[htbp]
\centering\small
\caption{Global batch scores, effective GCUPS, integer and half-integer extensions. RapidAffine denotes the median of three complete runs (two on 1024-sustained). Parasail is the strongest measured valid native rate for each configuration. Rows are grouped by extension. Ratios divide RapidAffine by Parasail.}
\label{tab:global-batch}
\setlength{\tabcolsep}{4pt}
\input{tables/final-global-rows}
\end{table}

\begin{figure}[htbp]
\centering
\includegraphics[width=.84\linewidth]{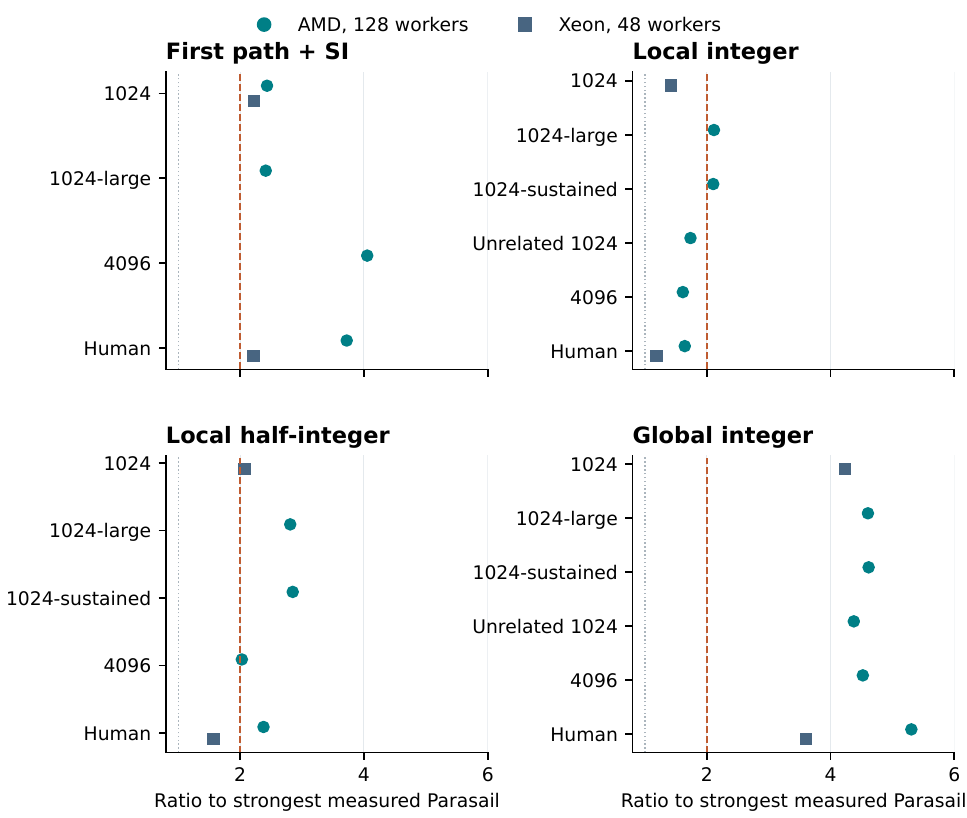}
\caption{Effective throughput ratios to the strongest valid matched Parasail rates on AMD with 128 workers and Xeon with 48 workers (Tables~\ref{tab:trace-si}, \ref{tab:local-integer}, \ref{tab:local-half} and \ref{tab:global-batch}). The dashed line marks a twofold ratio. Missing markers denote unmeasured configurations.}
\label{fig:final-comparison}
\end{figure}

Selective continuation extends high-throughput local scoring to the half-integer grid, where byte saturation occurs more frequently (Table~\ref{tab:local-half}). The strongest sustained native rate, 494.85 GCUPS, comes from the contemporary striped-16 repeats. Checksums agree exactly within each scoring grid. Figure~\ref{fig:final-comparison} summarizes the four operations at maximum hardware-thread concurrency.

\begin{table}[htbp]
\centering\small
\caption{Local half-integer batch scores, effective GCUPS. RapidAffine is the median of three complete runs, or two for 1024-sustained. Parasail is the highest observed valid matched native result. Ratio is RapidAffine divided by Parasail.}
\label{tab:local-half}
\input{tables/final-local-half-rows}
\end{table}
\FloatBarrier

\subsection{Which mechanisms account for the improvements?}
\label{sec:ablations}
The mechanism ablations disable the checkpoint selection, the selective continuation with adaptive lane recycling, or the checked nonnegative-byte decision individually, retaining all other enabled mechanisms. The global control sets the checkpoint area threshold to $2^{40}$ logical cells. The local continuation control changes the two predicates that allocate suffix checkpoints; the byte control changes the nonnegative dispatch predicate. Interleaved repetitions compare each control with RapidAffine. Table~\ref{tab:controlled} reports these experiments. The checkpoint-disabled alignment build passes the same 20,600 exact upstream comparisons, and both batch controls pass all 24,119 batch-score checks. The companion archive records the earlier arithmetic, storage and scheduling experiments.

\begin{table}[htbp]
\centering\small
\caption{Mechanism ablations, effective GCUPS. Each rate is the median of three interleaved runs. Checkpoint uses the independent global first-path workload on the half-integer grid. Continuation disables selective suffix checkpoints and adaptive lane recycling together for local half-integer scoring. Checked bytes uses local integer batch scores. The enabled and disabled configurations use the same source and remaining build flags.}
\label{tab:controlled}
\input{tables/final-controlled-rows}
\end{table}

\paragraph{Trace representations and memory.} At length 8192 the same-source checkpoint ablation reduces retained traced allocation from 41.02 to 9.25 MiB (77.44\% reduction) and peak traced allocation from 41.29 to 9.33 MiB. At length 4096 retained allocation falls from 11.01 to 3.13 MiB. The reproduction archive records earlier checkpoint, five-bit trace and allocation-reuse comparisons. The archived tie-heavy iterator test illustrates the cost of deferring work: construction at length 8192 falls from 14.65 to 8.02 ms, while fetching the next 63 paths increases from 1.11 to 1.31 ms (Table~\ref{tab:paths}).

With local rectangular checkpoints, the measured peak traced allocation through first-path retrieval and \code{counts()} is 2.16 MiB on eight different-family 4096-residue pairs and 3.17 MiB on eight same-family pairs. A dense byte trace alone occupies 16 MiB. Earlier paired individual score-versus-trace timings for the same Cartesian product appear in Appendix~\ref{sec:archived-si}.

\paragraph{Certified pruning.} Table~\ref{tab:bands} isolates the effect of certified bands on 8192-residue targets with the half-integer grid. The control removes the certified-band and normalized-loss build definitions and retains the dense kernels. Each rate is measured as a median of three interleaved runs. On all 64 pairs at each of the two copying parameters, independent diagnostic and dense-control builds match all 512 score and first-path-coordinate comparisons. The copying-parameter 1.0 inputs contain the three short indels but no added substitutions. The instrumented final code retains 0.4539\% and 0.3207\% of the logical local and global grids, respectively. Padded evaluated slots occupy 0.7728\% and 0.3907\%. With certification enabled, global scoring achieves 14,761.57 effective GCUPS compared with 518.89 in the control (28.45 times), equivalent to 219,884 completed pairs/s and approximately 57.7 billion evaluated vector slots/s. Local scoring achieves 13,567.04 effective GCUPS and 202,091 pairs/s. These high effective rates reflect the reduction in evaluated slots per logical grid. At copying probability 0.99, certified pruning increases throughput by factors of 6.28--16.16 across the four operation and mode combinations. Earlier lower-similarity screens show near-neutral dispatch overhead on the unrelated and 0.7-copying inputs (archived band reports).

\begin{table}[htbp]
\centering\small
\caption{Certified-band on/off comparison at nominal length 8192, AMD with 128 workers. Rates are medians of three interleaved repetitions. Effective GCUPS counts $mn$ cells. Retained and Slots give the diagnostic retained-cell and padded vector-slot fractions of the full grid $(m+1)(n+1)$, respectively, measured separately. All 64 pairs are certified in each case.}
\label{tab:bands}
\setlength{\tabcolsep}{3pt}
\input{tables/final-band-rows}
\end{table}

\paragraph{Adaptive precision.} For a sample of 16 queries on 1024, 71.40\% of local half-integer pairs require byte retry versus 3.125\% on the integer grid. Enabling selective continuation and adaptive recycling together raises the same-source rates: the 1024-large rate with 128 workers increases from 810.44 to 1,393.23 GCUPS (1.72 times), and the Human product increases from 875.00 to 1,130.11 with 64 workers and from 745.12 to 1,000.12 with 128 workers. For the checked low-score byte pass, same-source 1024-large rates with 128 workers increase from 1,870.30 to 1,949.55 GCUPS (1.04 times), with unrelated rates of 1,866.64 and 1,904.97 (1.02 times). Earlier stage-paired runs (Appendix~\ref{app:stages}) showed the same direction on these workloads. The variable-length Human case is approximately neutral. An exploratory version using the low threshold on variable-length streams and widening every uncertain lane decreased Human throughput by about 20--30\%; restricting it to uniform groups and retrying first with full-range bytes recovered performance. The detailed initial grouping and dispatch measurements appear in the companion archive.

\subsection{How do concurrency and scheduling affect throughput?}
\label{sec:scaling}
The sustained local integer workload favors 64 workers. Two 128-worker runs on AMD attain 1,978.49 and 1,969.65 GCUPS with approximately 124 and 125 effective CPUs. Native Parasail achieves 930.01 and 923.80 GCUPS in the same sessions, with a maximum recorded rate of 938.15. In the earlier related-target-grouping stage, sustained local occupancy is also close to the hardware-thread capacity, supporting the comparison across multi-million-pair workloads. Smaller and heterogeneous batches have more variable occupancy. Seven Human targets are longer than 7,000 residues (median target length 986). In five interleaved 128-worker scheduling runs, uneven chunks of 32, 32, 96 and 156 targets improve throughput from 1,276.97 to 1,346.65 GCUPS compared with uniform chunks of 64. Effective CPU counts rise from 98.00 to 114.25. Matched native Parasail reaches 828.11 GCUPS and 86.55 CPU equivalents. The uneven schedule reduces the largest estimated work units.

A small prepared collection can underfill its SIMD vector. With one target the sparse striped strategy obtains 13.48 GCUPS, compared with 1.33 for the initial batch implementation and 16.90 for individual scoring on a single pinned core. At 32 targets those rates are 37.28, 36.87 and 17.27. This motivates the individual-kernel fallback for underfilled groups. Other exact prototypes had mixed or negative effects: a 24-column temporal tile obtains 1,895.84 GCUPS versus 1,877.29 for 32 columns on 1024-large with 128 workers, while the 64-worker runs favor 32 columns (2,007.69 versus 1,973.67). An earlier native-thread prototype shared immutable profiles and inherited the process CPU mask. At 128 workers, its medians on Human, 4096 and Unrelated 1024 were 1,157.30, 1,708.17 and 1,857.25 GCUPS, compared with 1,291.43, 1,741.90 and 1,881.27 for individually pinned processes in that screen. The reported experiments retain pinned processes and the 32-column tile. The achieved rates depend on the dataset, architecture and resource occupancy, as discussed in Appendix~\ref{sec:reproducibility}.
\FloatBarrier

%% file: tables/batch-local-integer-rows.tex
\begin{tabular}{llrrrrr}
\toprule
Host & Corpus & Workers & RapidAffine & Parasail & MMseqs2 & Ratio\\
\midrule
AMD & 1024-large & 64 & 2,145.51 & 792.43 & 526.57 & 2.71\\
AMD & 1024-large & 128 & 1,979.82 & 935.68 & 488.32 & 2.12\\
AMD & 1024-sustained & 64 & 2,128.36 & 793.22 & -- & 2.68\\
AMD & 1024-sustained & 128 & 1,974.07 & 938.15 & -- & 2.10\\
AMD & Unrelated 1024 & 64 & 2,133.24 & 904.05 & -- & 2.36\\
AMD & Unrelated 1024 & 128 & 1,987.49 & 1,144.55 & -- & 1.74\\
AMD & 4096 & 64 & 1,869.99 & 1,126.80 & 342.76 & 1.66\\
AMD & 4096 & 128 & 1,729.54 & 1,072.29 & 258.62 & 1.61\\
AMD & Human & 64 & 1,681.68 & 958.59 & 87.34 & 1.75\\
AMD & Human & 128 & 1,363.17 & 828.99 & 83.68 & 1.64\\
Xeon & 1024 & 24 & 219.50 & 146.77 & 64.36 & 1.50\\
Xeon & 1024 & 48 & 222.81 & 156.42 & 62.65 & 1.42\\
Xeon & Human & 24 & 205.07 & 173.95 & 31.87 & 1.18\\
Xeon & Human & 48 & 214.12 & 180.83 & 30.38 & 1.18\\
\bottomrule
\end{tabular}

%% file: tables/final-global-rows.tex
\begin{tabular}{llrrrr}
\toprule
Host & Corpus & Workers & RapidAffine & Parasail & Ratio\\
\midrule
\multicolumn{6}{@{}l}{\emph{Extension $-1$}}\\
AMD & 1024-large & 64 & 1,935.41 & 379.83 & 5.10\\
AMD & 1024-large & 128 & 1,893.66 & 411.33 & 4.60\\
AMD & 1024-sustained & 64 & 1,958.22 & 372.18 & 5.26\\
AMD & 1024-sustained & 128 & 1,908.65 & 413.54 & 4.62\\
AMD & Unrelated 1024 & 64 & 1,857.03 & 369.94 & 5.02\\
AMD & Unrelated 1024 & 128 & 1,809.42 & 413.51 & 4.38\\
AMD & 4096 & 64 & 1,950.90 & 468.10 & 4.17\\
AMD & 4096 & 128 & 1,872.11 & 414.05 & 4.52\\
AMD & Human & 64 & 1,771.39 & 316.04 & 5.60\\
AMD & Human & 128 & 1,367.87 & 257.81 & 5.31\\
Xeon & 1024 & 24 & 222.44 & 50.47 & 4.41\\
Xeon & 1024 & 48 & 232.06 & 54.77 & 4.24\\
Xeon & Human & 24 & 214.12 & 58.97 & 3.63\\
Xeon & Human & 48 & 223.78 & 62.16 & 3.60\\
\midrule
\multicolumn{6}{@{}l}{\emph{Extension $-0.5$}}\\
AMD & 1024 & 64 & 1,852.70 & 372.63 & 4.97\\
AMD & 1024 & 128 & 1,776.80 & 410.22 & 4.33\\
AMD & 1024-large & 128 & 1,860.82 & 413.69 & 4.50\\
AMD & Human & 64 & 1,768.71 & 314.82 & 5.62\\
AMD & Human & 128 & 1,410.73 & 258.31 & 5.46\\
Xeon & 1024 & 48 & 231.36 & 45.62 & 5.07\\
\bottomrule
\end{tabular}

%% file: tables/final-local-half-rows.tex
\begin{tabular}{llrrrr}
\toprule
Host & Corpus & Workers & RapidAffine & Parasail & Ratio\\
\midrule
AMD & 1024-large & 64 & 1,445.52 & 444.20 & 3.25\\
AMD & 1024-large & 128 & 1,388.94 & 494.53 & 2.81\\
AMD & 1024-sustained & 128 & 1,409.62 & 494.85 & 2.85\\
AMD & Human & 64 & 1,131.36 & 547.49 & 2.07\\
AMD & Human & 128 & 1,003.72 & 422.27 & 2.38\\
AMD & 4096 & 64 & 974.05 & 499.16 & 1.95\\
AMD & 4096 & 128 & 903.29 & 445.73 & 2.03\\
Xeon & 1024 & 24 & 171.32 & 77.14 & 2.22\\
Xeon & 1024 & 48 & 174.29 & 84.24 & 2.07\\
Xeon & Human & 24 & 163.95 & 100.79 & 1.63\\
Xeon & Human & 48 & 165.64 & 105.85 & 1.56\\
\bottomrule
\end{tabular}

%% file: tables/final-controlled-rows.tex
\begin{tabular}{llrrrr}
\toprule
Mechanism & Corpus & Workers & Off & On & Ratio\\
\midrule
Checkpoint & Independent 4096 & 64 & 206.08 & 378.05 & 1.83\\
Checkpoint & Independent 4096 & 128 & 194.57 & 459.81 & 2.36\\
Checkpoint & Independent 8192 & 64 & 210.60 & 377.50 & 1.79\\
Checkpoint & Independent 8192 & 128 & 199.37 & 449.36 & 2.25\\
Continuation & 1024-large & 128 & 810.44 & 1,393.23 & 1.72\\
Continuation & Human & 64 & 875.00 & 1,130.11 & 1.29\\
Continuation & Human & 128 & 745.12 & 1,000.12 & 1.34\\
Checked bytes & 1024-large & 128 & 1,870.30 & 1,949.55 & 1.04\\
Checked bytes & Unrelated 1024 & 128 & 1,866.64 & 1,904.97 & 1.02\\
\bottomrule
\end{tabular}

%% file: tables/final-band-rows.tex
\begin{tabular}{rlrr|rr|rr}
\toprule
& & & & \multicolumn{2}{c|}{Score GCUPS} & \multicolumn{2}{c}{First-path GCUPS}\\
Copy & Mode & Retained (\%) & Slots (\%) & Off & On & Off & On\\
\midrule
1.0 & Local & 0.4539 & 0.7728 & 271.84 & 13,567.04 & 219.81 & 7,671.13\\
1.0 & Global & 0.3207 & 0.3907 & 518.89 & 14,761.57 & 442.86 & 9,255.83\\
0.99 & Local & 2.8090 & 2.9010 & 264.78 & 4,278.94 & 213.80 & 2,335.47\\
0.99 & Global & 2.3325 & 2.4215 & 515.94 & 4,988.10 & 445.66 & 2,799.26\\
\bottomrule
\end{tabular}

%% file: sections/A_stagewise.tex
\section{Additional validation and iterator experiments}
\label{app:stages}
This appendix records targeted verification, tied-path iterator performance, and independent-pair comparisons. The older source-by-source experimental history and provenance are in the companion reproduction archive.

\subsection{Targeted verification}
The maximum-state suite enumerates binary-alphabet sequences across affine scoring regimes. Difference suites exercise arithmetic bounds, asymmetric gaps and strip boundaries. Compact-code and checkpoint suites test tied predecessors, replay and object lifetimes. The checkpoint corpus covers GCC and Clang builds, AVX2 and AVX variants on AMD, and AVX-only builds on Xeon, with forced checkpoint widths and reuse/shift controls.

\begin{table}[htbp]
\centering
\caption{Targeted checks and differential workloads. Counts denote cases in the named suites (intermediate stages and the final implementation). Suites can share inputs. The checkpoint suite uses five unit-test modules. The initial final run uses two of those modules (140 cases), and the expanded final run uses all five (167 cases, including four tests added after the checkpoint stage). All four AVX2/AVX builds pass the expanded suite.}
\label{tab:validation}
\begin{tabular}{lr}
\toprule
Suite & Cases\\
\midrule
Global checkpoint-stage unit tests & 163\\
RapidAffine core two-module unit suite & 140\\
RapidAffine full five-module unit suite & 167\\
General differential corpus & 20,600\\
Maximum-state & 18,906\\
Byte-difference boundaries & 439\\
Shifted byte-difference boundaries & 1,644\\
Five-bit trace codes & 114\\
Local score range and saturation & 5,640\\
Packed paths and iteration & 2,003\\
Trace-buffer lease lifetime & 5\\
Checkpoint tile and lifetime behavior & 152\\
Reviewed human-protein pairs & 341\\
Direct counts differential & 5,000\\
Final batch score suite (total) & 24,119\\
\quad Local and fallback & 10,793\\
\quad Global & 9,464\\
\quad Half-integer local/global & 2,592\\
\quad Selective saturation continuation & 374\\
\quad Checked nonnegative-byte arithmetic & 896\\
\bottomrule
\end{tabular}
\end{table}

\FloatBarrier
\subsection{Trace allocation and tied-path iteration}
\label{sec:throughput}
\paragraph{Retained memory and iterator performance.} Retained traced allocation, measured with Python's \code{tracemalloc} after creating a global alignment, includes rounded leased-buffer capacity and associated Python objects. In the checkpoint comparison at length 8192 retained memory falls from 41.02 to 9.25 MiB (77.4\% reduction). At length 4096 it falls from 11.01 to 3.13 MiB. The tie-heavy iterator test uses a zero-valued two-symbol substitution matrix, gap scores $-1/0$, and homopolymer inputs of lengths $m$ and $m+1$, yielding $m+1$ tied paths. Table~\ref{tab:paths} reports median construction, first-path retrieval, path-counting and next-63-path times over three trials. Deferred replay reduces construction and counting time while modestly increasing subsequent retrieval time.

\begin{table}[tb]
\centering\small
\caption{Tie-heavy iterator experiment, median of three trials. Times in milliseconds for each phase. The first-path measurement excludes construction. The count is verified to equal $m+1$.}
\label{tab:paths}
\input{tables/path-rows}
\end{table}

\paragraph{External traceback memory.} To compare memory on the same footing, each fresh process imports both engines, loads the same BLOSUM62 matrix, and constructs the same length-$n$ protein pair at copying probability 0.7 using three deterministic seeds. Both engines retrieve their first complete global optimum with gap scores $-10/-0.5$. Parasail scales scores and costs by two and returns a CIGAR; RapidAffine retains its iterator and first path. The change in Linux \code{VmHWM} from the prepared state to path retrieval measures peak resident growth, including native allocations. At length 4096, RapidAffine's median increase is 2.67 MiB (range 2.52--2.72), while valid scan-16 uses 32.46 MiB in all three trials. At length 8192 the scores require scan-32, which uses 256.39 MiB in all trials, versus 8.87 MiB (8.87--8.89) for RapidAffine. All scores agree pairwise. This is an OS resident-memory measurement on the matched first-path workload, separate from the traced allocator bytes used for the internal ablation.

\input{sections/4_real_proteins}
\subsection{Additional independent-pair and path comparisons}
\label{sec:independent-baselines}
The historical strong-baselines screen uses the half-integer 0.7-copying independent-pair workload. For 8192-residue global first paths on AMD with 128 workers, the candidate reaches 443.53 effective GCUPS, compared with 3.54 for Biopython 1.89 and 13.68 for Parasail. The corresponding local rates are 217.72, 2.36 and 13.25 GCUPS. At length 256 the candidate global/local rates are 133.03/98.51 GCUPS, compared with Parasail's 169.57/144.76. Xeon with 48 workers global retrieval at 8192 reaches 80.13 GCUPS against 1.53 for the release and 5.72 for Parasail.

\paragraph{Individual scores and first-path SI.}
\label{sec:archived-si}
On the same 4096 Cartesian product and source, individual scores and first paths plus SI reach 1,048.98 and 1,001.17 GCUPS with 128 workers, and 985.90 and 873.14 GCUPS with 64 workers. These timings isolate the cost of retrieval and SI beyond individual scoring.

%% file: tables/path-rows.tex
\begin{tabular}{rlrrrr}
\toprule
Length & Build & Creation & First path & Count & Next 63 paths\\
\midrule
4096 & Previous & 3.831 & 0.060 & 221.49 & 0.559\\
4096 & Checkpoint & 2.242 & 0.097 & 93.49 & 0.675\\
8192 & Previous & 14.645 & 0.112 & 890.98 & 1.113\\
8192 & Checkpoint & 8.015 & 0.171 & 349.05 & 1.305\\
\bottomrule
\end{tabular}

%% file: sections/4_real_proteins.tex
\subsubsection{Reviewed human-protein benchmark}
\label{sec:real}
To evaluate performance on real protein sequences, we sample reviewed UniProtKB/Swiss-Prot records \citep{uniprot2025knowledgebase} for \textit{Homo sapiens}. The archived FASTA responses come from UniProtKB release 2026\_04 (4 November 2026), retrieved on 22 December 2026. Each REST query filters for \code{reviewed:true}, organism identifier 9606, and one of six length windows (200--300, 450--600, 900--1100, 1800--2300, 3500--4500, 7000--9000). The API returns at most 64 entries per window, yielding 64, 64, 64, 64, 53 and 7 entries respectively. Records are sorted by identifier and screened for residues belonging to the BLOSUM62 alphabet. Up to 64 distinct unordered pairs are then drawn without replacement within each sample, using random seed 20261222. The last sample supplies all 21 possible pairs. This yields 341 pairs in total. The exact FASTA responses, accessions, sequence versions, selected pair manifest, API query and content hashes identify the workload independently of changes to the online resource. The protein records are attributed to the UniProt Consortium under CC BY 4.0.

The global checkpoint stage uses the same scoring scheme and independent-worker measurement as the synthetic pairs. Both CPU generations reproduce the scalar reference digests for all 341 pairs, including scores, first-path coordinates, identity, mismatch and gap counts. Table~\ref{tab:real} shows throughput at the maximum worker counts across the six length windows.

\begin{table}[tb]
\centering\small
\caption{Complete global first-alignment throughput on the reviewed human-protein benchmark. The lengths are observed minima and maxima across the selected pairs. All rates are pairs/s. The final column groups use the default dispatch with 128 and 48 workers, respectively.}
\label{tab:real}
\setlength{\tabcolsep}{3.8pt}
\input{tables/real-protein-rows}
\end{table}

The improvement is also present for unrelated synthetic inputs. Sampling the two sequences independently at the same nominal length (copying probability parameter zero) changes the alignment path distribution. At 128 workers on the Threadripper, the length-4096 rates are 11,636 pairs/s for the predecessor and 25,911 pairs/s for the global checkpoint build, and at length 8192 they are 2,914 and 6,493 pairs/s. The checkpoint speedup persists for these independently sampled pairs.

%% file: tables/real-protein-rows.tex
\begin{tabular}{rr|rrr|rrr}
\toprule
& & \multicolumn{3}{c|}{5995WX, 128 workers} & \multicolumn{3}{c}{E5, 48 workers}\\
Length range & Pairs & Scalar & Previous & Final & Scalar & Previous & Final\\
\midrule
202--298 & 64 & 86,873 & 2,038,984 & 2,013,240 & 24,571 & 377,414 & 377,225\\
457--598 & 64 & 17,941 & 728,768 & 745,377 & 5,331 & 139,179 & 148,700\\
901--1100 & 64 & 4,796 & 258,006 & 308,539 & 1,444 & 47,890 & 61,926\\
1804--2285 & 64 & 1,117 & 33,082 & 97,505 & 355 & 8,009 & 18,510\\
3515--4493 & 64 & 233 & 11,073 & 26,503 & 79 & 3,194 & 4,732\\
7081--8797 & 21 & 56 & 1,828 & 6,591 & 23 & 677 & 1,249\\
\bottomrule
\end{tabular}

%% file: sections/A_uniref90.tex
\section{UniRef90 sampling, candidate refinement and scaling protocol}
\label{sec:uniref}
\subsection{Data and implementation}
The UniRef90 FASTA archive labeled 2026\_03 contains 121,494,192 records and 45,545,048,538 residues. The 32,107,879,019-byte gzip file is identified by its archived SHA-256 in the supplementary README. The sampler streams the complete uncompressed archive, hashing each accession using FNV-1a with the seed 20261227 XORed with its offset basis, followed by the SplitMix64 finalizer. A priority threshold of $\lfloor(2^{64}-1)/1000\rfloor$ gives a deterministic hash presample. Within each of the length intervals $[64,256)$, $[256,512)$, $[512,1024)$ and $[1024,2048)$, we select the 512 lowest priorities among records containing only the 20 standard amino acids. The eligible presample counts are 49,577, 44,436, 18,230 and 4,311. The first 256 selected records in hash order in each interval form the queries and the remainder form the disjoint targets. The resulting query and target lengths sum to 656,944 and 640,338. The sampling design balances length strata for an implementation experiment. The exact FASTA files and provenance TSV provide the source identifiers and support reproduction without the complete database.

The benchmarks use the published CPython 3.12 manylinux RapidAffine 0.1.0 wheel, Biopython 1.89 and NumPy 2.5.5 in a fresh isolated environment. The Biopython comparison imports its ordinary \code{Bio.Align.PairwiseAligner}. Both Python engines allocate shared double score arrays. The benchmarking parent orders targets by descending length, groups them into chunks of 128, and orders tasks by the product of the query length and the sum of the chunk's target lengths. The batch engine prepares a profile per chunk once. Each forked worker pins itself to one hardware thread, takes work via a shared locked counter and scatters disjoint results into the score array. The alternative thread executor uses the same scheduling and separate aligner instances with shared immutable profiles; we test chunks of 128, 256, 512 and 1,024 targets for both local and global scores; the process executor is screened at the same chunk sizes. For the first-path operation, it also stores the SI as a double. Native Parasail uses the C harness with timed per-query profile generation and saturation fallback. All results use integer BLOSUM62 and $-10/-1$ affine gap penalties, with an opening cost for the first gap column and extension costs for subsequent columns. We screen saturated, direct 16-bit and direct 32-bit scan/striped implementations for scoring and scan/SSW for first-path retrieval. Direct global scan-16 is the strongest Parasail score variant. The Opal harness is compiled with AVX2, sorts targets by length, and tests simple and bucketed overflow handling. The ksw2 harness uses the SSE4.1 generic substitution-matrix path, with gap-open offset $9$ and extension $1$ (ksw2 charges extension for every gap residue), no band or Z-drop, and exact score-only mode. W occupies the first alphabet code, supplying the bound from the largest diagonal substitution entry. Both native competitors materialize the ordered array and are validated elementwise. The score checksum is also verified on each timed repetition. For equal score optima, tie ordering can differ across libraries.

The exact score matrix from RapidAffine agrees elementwise with the Biopython reference for the full local product. The SHA-256 of its little-endian float64 array is recorded in all of the Python score measurements. The global runs are independently compared via their full-array hashes. Score checksums also agree with the native Parasail harness. In the first-path comparison, the Biopython and RapidAffine score hashes and aggregate SI sums agree; the Parasail path choice follows its own tie policy.

\subsection{Measurement boundaries and full-call costs}
\label{sec:uniref-timing}
The Python benchmark times the task construction and optional target profile setup, creation of a new worker group, the parallel work (including shared scheduling and score scatter), and joining and collecting the results. FASTA parsing is performed once before the timed experiment. The native Parasail wrapper records both the C harness's internal interval and its subprocess wall time (including FASTA parsing). The prepared throughput in the main text is $W/(T_{\rm prep}+T_{\rm parallel})$ for the Python engines and the internal elapsed rate for native harnesses, whose initial FASTA reading, encoding, and ordering precede the barrier. Per-query Parasail profile creation and Opal search setup are timed. The full-call rate includes startup and collection. MMseqs2 uses existing input databases and a synthetic full prefilter, and writes all alignment database entries during its timed alignment command. Its end-to-end search with a real heuristic prefilter is evaluated separately. Both timing boundaries are reported in Table~\ref{tab:uniref90}. The reference Bio.Align runs have one repeat per worker count. Five interleaved same-session repeats compare the process group, initial thread group and the strongest native Parasail score strategy (striped-sat locally and scan-16 globally). Other screens use two or three repetitions. The selected strategy maximizes median throughput independently for each worker count and timing scope; the corresponding ranges and repeat counts appear below.

\begin{table}[htbp]
\centering\small
\caption{Native Parasail strategy screen, prepared alignment interval (effective GCUPS). Direct 16-bit results are checked and widened on saturation. All score sums agree. The five-repeat same-session recheck is reported in the selected-strategy table.}
\label{tab:para-strategies}
\input{tables/parasail-strategy-rows}
\end{table}

\begin{table}[htbp]
\centering\small
\caption{Dispersion of the selected UniRef90 strategies, effective GCUPS. $n$ gives the number of repeats for prepared/full timing; ranges show the minimum and maximum individual rates. Median rates use median elapsed time.}
\label{tab:real-dispersion}
\setlength{\tabcolsep}{3pt}
\input{tables/uniref90-dispersion-rows}
\end{table}

\paragraph{Independent-query sample.} A second full scan with the same deterministic hash and four length strata retains 3,072 sequences per stratum. The first 1,024 become queries and the remainder targets. The resulting 4,096-by-8,192 disjoint product is evaluated once per comparison. Three interleaved repetitions of RapidAffine and Parasail, and a native Opal product check and repetitions, measure full-call scores on this longer workload. The Opal array hash agrees with the RapidAffine hash on all 33,554,432 scores; every Parasail score checksum agrees. The stream sample and all timings are archived separately from the small-grid experiment.

\subsection{Strong-scaling model and worker coordination}
The fixed-work experiment evaluates each query/profile block four times in one worker, reusing the prepared profile in a tight loop before scattering the final score array. The output hash verifies exact score equivalence at every worker count. The worker compute-to-coordination ratio uses the sum of wall intervals spent in alignment calls divided by the sum of measured scheduling and score-scatter intervals across workers. Worker CPU occupancy uses the sum of process CPU seconds divided by $pT_{\rm parallel}$. These are measured software-level communication and occupancy indicators. Table~\ref{tab:uniref-scaling} decomposes elapsed time. We fit an Amdahl-style phenomenological model \citep{amdahl1967validity}, with nonnegative coefficients of $a/p+b+c(p-1)$ by least squares on relative residuals for $p\in\{1,2,4,8,16,32,64\}$; the fit describes the physical-core regime. The 128-worker configuration adds SMT siblings and is measured independently. The empirical model summarizes the measured cross-core behavior, with uncontrolled core frequency and shared-resource effects. Its coefficients are not independently identifiable physical times.

\begin{table}[htbp]
\centering
\caption{UniRef90 strong-scaling phase times in seconds (four passes). $R$ is worker-computation/coordination time ratio, $U$ is CPU occupancy in percent, and $S$ is full-call speedup. Medians of phase and total time are calculated independently.}
\label{tab:uniref-scaling}
\small
\setlength{\tabcolsep}{3.5pt}
\input{tables/uniref90-scale-rows}
\end{table}
\input{sections/A_uniref_model_results}

For a full score array, the application payload is $Q_{\rm app}=\sum_i m_i+\sum_j n_j+8N_qN_t$ bytes and the logical grid work is $W=(\sum_i m_i)(\sum_j n_j)$. The original UniRef90 sample gives $W/Q_{\rm app}=43{,}431$ logical cells per byte. For internal execution a roofline-style lower bound is $T_{\rm parallel}\ge\max(W_{\rm exec}/C_p,Q_{\rm mem}/B_p)$, with actual executed DP work, memory traffic, and attainable compute and memory rates \citep{williams2009roofline}. The measured application payload is distinct from internal DP memory traffic; the model requires hardware counters to separate compute and data-movement constraints.

\input{sections/A_hpc_details}
\input{sections/A_remote_hosts}

\subsection{MMseqs2 candidate adapter}
The MMseqs2 prefilter is run with sensitivity 7.5, at most 300 candidates per query, and masking and composition correction disabled. The paired query/target identifiers are exported through \code{createtsv}. A small separate command-line adapter reads the public RapidAffine package and the two FASTA inputs. For each query, score-only refinement invokes \code{score\_many} on its candidate list; first-path refinement calls \code{align}, extracts optimal coordinates, and computes SI. Results are sorted by exact raw score and written to a TSV. The adapter shares the existing biological sequence objects and substitution matrix library with Biopython. Its scoring semantics can therefore be compared directly against the exhaustive reference matrix. We time the native align module and the exact adapter after the same candidate generation, including the export and serialization costs of the adapter. The exhaustive optimum-retention statistic counts queries for which the candidate set contains at least one target with the maximal exact full-product score. It characterizes the candidate filter against the exact objective without requiring a biological homology annotation.

\input{sections/A_candidate_results}

%% file: tables/parasail-strategy-rows.tex
\begin{tabular}{lrrrr}
\toprule
& \multicolumn{2}{c}{Local} & \multicolumn{2}{c}{Global}\\
Strategy & 64 & 128 & 64 & 128\\
\midrule
striped-sat & 758.1 & 1,007.2 & 179.1 & 198.7 \\
scan-sat & 330.0 & 431.8 & 169.2 & 205.3 \\
striped-16 & 566.0 & 662.8 & 288.3 & 305.1 \\
scan-16 & 303.3 & 328.6 & 338.8 & 397.4 \\
striped-32 & 285.5 & 305.9 & 212.4 & 206.3 \\
scan-32 & 184.5 & 190.9 & 208.8 & 194.9 \\
\bottomrule
\end{tabular}

%% file: tables/uniref90-dispersion-rows.tex
\begin{tabular}{lllrll}
\toprule
Mode & Workers & Engine & $n$ & Prepared [min, max] & Full [min, max]\\
\midrule
local & 64 & RapidAffine pair & 3/3 & 876.6 [876.0, 877.5] & 697.9 [689.7, 698.5] \\
local & 64 & RapidAffine proc. & 3/5 & 1,989.9 [1,971.0, 2,003.8] & 1,200.9 [1,190.7, 1,208.6] \\
local & 64 & RapidAffine thread & 3/3 & 1,850.5 [1,838.9, 1,903.6] & 1,341.1 [1,325.0, 1,374.3] \\
local & 64 & Opal & 3/3 & 785.4 [774.1, 787.3] & 748.5 [739.5, 749.5] \\
local & 64 & Parasail & 5/5 & 786.1 [784.2, 787.4] & 769.8 [767.9, 772.2] \\
local & 128 & RapidAffine pair & 3/3 & 1,027.7 [1,010.2, 1,036.4] & 634.6 [610.4, 654.0] \\
local & 128 & RapidAffine proc. & 3/5 & 1,874.0 [1,815.7, 1,874.2] & 862.3 [856.7, 872.5] \\
local & 128 & RapidAffine thread & 3/3 & 1,785.8 [1,782.5, 1,792.1] & 1,070.5 [1,067.6, 1,071.3] \\
local & 128 & Opal & 3/3 & 742.0 [741.8, 748.5] & 704.4 [704.0, 709.2] \\
local & 128 & Parasail & 5/5 & 1,047.5 [1,024.8, 1,049.6] & 1,009.9 [989.4, 1,014.5] \\
global & 64 & RapidAffine proc. & 3/5 & 1,815.7 [1,653.1, 1,820.4] & 1,134.6 [1,111.2, 1,136.6] \\
global & 64 & RapidAffine thread & 3/3 & 1,678.8 [1,668.9, 1,687.0] & 1,261.6 [1,245.6, 1,270.8] \\
global & 64 & Opal & 3/3 & 396.9 [392.7, 397.0] & 388.0 [387.2, 388.4] \\
global & 64 & ksw2 & 3/3 & 52.4 [51.3, 53.3] & 52.3 [51.2, 53.2] \\
global & 64 & Parasail & 5/5 & 344.4 [343.2, 345.7] & 341.8 [340.4, 343.1] \\
global & 128 & RapidAffine proc. & 3/5 & 1,789.1 [1,783.1, 1,794.0] & 829.7 [822.4, 837.7] \\
global & 128 & RapidAffine thread & 3/3 & 1,713.8 [1,696.2, 1,719.8] & 1,036.9 [1,031.6, 1,047.0] \\
global & 128 & Opal & 3/3 & 400.8 [396.6, 400.8] & 389.6 [385.8, 390.8] \\
global & 128 & ksw2 & 3/3 & 54.4 [54.3, 54.5] & 54.2 [54.1, 54.3] \\
global & 128 & Parasail & 3/3 & 397.4 [388.6, 398.0] & 393.0 [383.7, 393.1] \\
identity & 64 & RapidAffine pair & 2/2 & 535.9 [535.3, 536.4] & 460.4 [458.1, 462.7] \\
identity & 64 & Parasail & 2/2 & 340.5 [339.9, 341.0] & 333.5 [333.0, 333.9] \\
identity & 128 & RapidAffine pair & 2/2 & 648.8 [648.6, 649.0] & 468.6 [463.6, 473.6] \\
identity & 128 & Parasail & 2/2 & 428.8 [428.8, 428.9] & 412.9 [412.6, 413.1] \\
\bottomrule
\end{tabular}

%% file: tables/uniref90-scale-rows.tex
\begin{tabular}{rrrrrrrrr}
\toprule
$p$ & Prepare & Launch & Parallel & Collect & Total & $R$ & $U$ & $S$\\
\midrule
1 & 0.014 & 0.015 & 36.972 & 0.016 & 37.017 & 957.2 & 100.0 & 1.00 \\
2 & 0.011 & 0.012 & 18.188 & 0.016 & 18.228 & 908.8 & 100.0 & 2.03 \\
4 & 0.011 & 0.018 & 9.259 & 0.016 & 9.305 & 802.4 & 100.0 & 3.98 \\
8 & 0.010 & 0.026 & 4.917 & 0.015 & 4.969 & 705.1 & 100.0 & 7.45 \\
16 & 0.012 & 0.034 & 2.515 & 0.016 & 2.577 & 625.2 & 100.0 & 14.37 \\
32 & 0.014 & 0.061 & 1.274 & 0.018 & 1.372 & 448.9 & 99.9 & 26.99 \\
64 & 0.012 & 0.122 & 0.780 & 0.025 & 0.941 & 244.2 & 99.7 & 39.36 \\
128 & 0.012 & 0.241 & 0.835 & 0.040 & 1.129 & 202.8 & 99.1 & 32.79 \\
\bottomrule
\end{tabular}

%% file: sections/A_uniref_model_results.tex
The relative-time fit yields $a=36.90$ s, $b=0.164$ s, and $c=0.00307$ s per added worker, with relative root-mean-square error 2.15\% across the seven physical-core operating points. The fitted intercept of 0.164 s exceeds the measured one-worker nonparallel time of approximately 0.045 s. It absorbs departures from ideal $1/p$ scaling as well as launch and collection. Accordingly the fit is descriptive; it cannot identify a physical serial fraction or separate active-core frequency from memory and execution efficiency. The full-call efficiency is 61.5\% with 64 workers and 25.6\% with 128 workers.

\paragraph{Streaming bandwidth calibration.}
We measure sustained memory-array payload transfer using a STREAM-style triad, $A_i=B_i+\alpha C_i$, on three one-GiB double arrays. The arrays are initialized in parallel, the same hardware threads are pinned as in the alignment experiment, and the median of six timed repetitions after warmup gives the rate for two loads and one store (24 bytes per element). The observed throughput is 30.9, 68.9, 103.0, 115.0 and 112.5 GB/s at 1, 16, 32, 64 and 128 workers, respectively. A dense one-byte predecessor-record stream would have a record-only effective bandwidth budget of approximately 115 GCUPS with 64 workers if each retained byte were transferred once at the measured streaming rate. The $0.125$-byte asymptotic global checkpoint density increases the corresponding budget to approximately 920 GCUPS. These budgets isolate the record stream in this analytical traffic model. Actual cell execution also uses state and profile traffic, cache reuse and replay. The calibration supplies an independent streaming-bandwidth scale for interpreting resource saturation. Physical DP memory transfers can be quantified with hardware counters in future work.

%% file: sections/A_hpc_details.tex
\subsection{Frequency sampling and executor-amortization analysis}
\label{sec:hpc-details}
Three repeated runs at each reported setting use the same published wheel and immutable corpus. On the AMD host, Linux reports \code{amd-pstate-epp} with the powersave governor. The process coordinator samples \code{cpuinfo\_avg\_freq} on one logical thread of each active physical core at approximately 50-ms intervals. This hardware-feedback quantity is documented by Linux \citep{linuxcpufreq}. We retain samples in the central 80\% of the barrier-delimited parallel phase. Native Parasail runs on the independent-query sample use the central 80\% of subprocess wall time, with the native timed interval used for throughput. Table~\ref{tab:hpc-freq} reports the median sampled mean over the three runs, the range, and median parallel throughput. The matched RapidAffine runs on the large stream also use the barrier-delimited central 80\% interval. Raw records retain all individual core readings and timing boundaries. The local one-worker run supplies the normalization reference; the ratio compares cells per estimated physical-core cycle. The host's \code{perf\_event\_paranoid=4} prevents hardware events from being read; estimates of clock-normalized throughput therefore use sampled clock rates. No clock governor or machine settings were changed.

\begin{table}[htbp]
\centering\small
\caption{Sampled frequency and parallel throughput (three repeats). The repeated grid evaluates four passes per query/profile block; the stream evaluates distinct queries once. The ratio to the optimistic arithmetic roof uses Equation~\eqref{eq:compute-roof} for RapidAffine byte paths.}
\label{tab:hpc-freq}
\setlength{\tabcolsep}{3pt}
\input{tables/hpc-frequency-rows}
\end{table}

\paragraph{Instruction and packing accounting.} In the disassembled released AVX2 global kernel's four-row body, 16 signed maxima, 10 byte subtractions, six byte additions and four saturating additions update 128 independent logical positions; the local checked-byte body contains 20 signed maxima, 12 additions and four unsigned saturating subtractions. The extracted machine-code excerpts and instruction counts are archived. The ideal issue rate of four vector arithmetic instructions per physical-core cycle is a generous issue-width bound from the AMD architecture guide \citep{amd2020optimization}; dependency chains, memory operands, register movement and loop overhead reduce the realizable rate. The factor $\eta_{\rm pad}$ is computed from the length-sorted 128-target grouping, the 32-lane and 32-column tile dimensions, and the stream-selection condition from the global profile builder. Both real-data products use full-width regular groups at this chunk size and have no striped fallback; the small and large samples schedule 673,728 and 5,218,400 target columns including padded lanes, respectively. The corresponding useful target columns are 640,338 and 5,187,466. The global byte-difference path does not need a score-width retry within its representability guards. The local byte retry percentage counts pairs, so it characterizes the occurrence of wider work while the exact suffix work fraction would require separate slot instrumentation.

\begin{figure}[htbp]
\centering
\includegraphics[width=.9\linewidth]{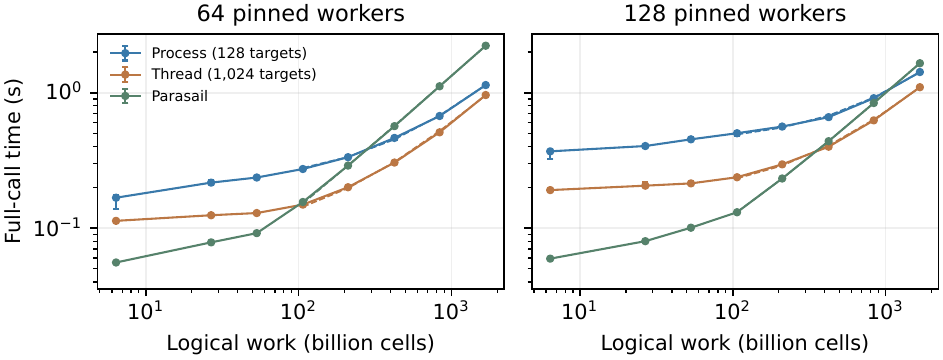}
\caption{Full-call cost versus independent-query work on the same target collection. Solid lines connect measured medians, error bars span repetitions, and dashed lines give the affine fits on sizes with at least 256 queries.}
\label{fig:hpc-amortization}
\end{figure}

\paragraph{Variable-work calibration.} The nested-query sweep uses 1,024 disjoint targets from the enlarged UniRef90 corpus (256 from each of the four length strata). Query counts are 16, 64, 128, 256, 512, 1,024, 2,048 and 4,096, taking equal nested prefixes from each stratum. Each independent query is visited once. At each size and worker count, the three executors run consecutively for three repeats, with process chunks of 128 targets, thread chunks of 1,024 targets, and native Parasail striped-sat. All complete score-array hashes and native score sums match. We fit the nonnegative intercept and slope by least squares on median full-call time for the five sizes from 256 through 4,096 queries, where enough query work is available to occupy the worker group. The fitted coefficients and residuals are in Table~\ref{tab:hpc-fit}. Thresholds from the two affine functions lie within the observed crossing intervals for thread versus Parasail (53.2--106.7 and 210.7--424.2 billion cells at 64 and 128 workers). Process versus Parasail crosses in 210.7--424.2 and 837.7--1,678.3 billion cells. Figure~\ref{fig:hpc-amortization} shows both the measured medians and ranges and the saturated-regime fits.

\begin{table}[htbp]
\centering\small
\caption{Full-call amortization model fitted to the saturated-size portion of the nested-query sweep. Intercepts capture fixed costs and fitted rates include variable computation and output handling.}
\label{tab:hpc-fit}
\input{tables/hpc-amortization-rows}
\end{table}

%% file: tables/hpc-frequency-rows.tex
\begin{tabular}{llrrrrr}
\toprule
Engine / grid & Mode & Workers & GHz [min, max] & GCUPS & Cells/core/cycle & $R/C_{\rm peak}$\\
\midrule
Parasail / stream & local & 64 & 3.271 [3.240, 3.296] & 785.8 & 3.75 & -- \\
Parasail / stream & local & 128 & 2.747 [2.738, 2.757] & 1,051.1 & 5.98 & -- \\
RapidAffine / stream & local & 64 & 3.123 [3.114, 3.132] & 2,013.6 & 10.07 & 70.8\% \\
RapidAffine / stream & local & 128 & 2.808 [2.803, 2.814] & 1,963.1 & 10.92 & 76.8\% \\
RapidAffine / repeated & global & 64 & 3.353 [3.348, 3.354] & 1,983.1 & 9.24 & 65.0\% \\
RapidAffine / repeated & global & 128 & 2.934 [2.931, 2.936] & 1,936.3 & 10.31 & 72.5\% \\
RapidAffine / repeated & local & 1 & 4.494 [4.494, 4.498] & 46.7 & 10.39 & 73.1\% \\
RapidAffine / repeated & local & 64 & 3.279 [3.276, 3.286] & 2,180.1 & 10.39 & 73.1\% \\
RapidAffine / repeated & local & 128 & 2.894 [2.883, 2.897] & 2,039.6 & 11.01 & 77.4\% \\
\bottomrule
\end{tabular}

%% file: tables/hpc-amortization-rows.tex
\begin{tabular}{rlrrr}
\toprule
Workers & Executor & Intercept (s) & Fitted rate (GCUPS) & Relative RMSE\\
\midrule
64 & Process (128 targets) & 0.220 & 1,826.0 & 1.4\% \\
64 & Thread (1,024 targets) & 0.088 & 1,934.7 & 2.1\% \\
64 & Parasail & 0.012 & 758.4 & 1.1\% \\
128 & Process (128 targets) & 0.429 & 1,702.9 & 1.8\% \\
128 & Thread (1,024 targets) & 0.174 & 1,825.2 & 1.6\% \\
128 & Parasail & 0.028 & 1,033.6 & 0.2\% \\
\bottomrule
\end{tabular}

%% file: sections/A_remote_hosts.tex
\subsection{Additional dual-socket CPU measurements}
\label{sec:remote-hosts}
We repeat the exact UniRef90 score-array workload on a dual-socket EPYC 7763 (128 physical cores, 256 hardware threads, two NUMA nodes) and dual-socket EPYC 7K62 (96 physical cores, 192 hardware threads, two NUMA nodes). Both hosts use the same public RapidAffine 0.1.0, CPython 3.12.3, Biopython 1.89, NumPy 2.5.5 and native Parasail 2.6.2 library. The 7763 starts idle and is exercised with 64 workers on the first socket, 128 physical cores across sockets and 256 SMT workers. Its two NUMA domains have 16 shared last-level cache instances. Profiles are allocated in the Python parent and shared by pinned workers under ordinary operating-system memory placement. We also measure coarse pinned threads with 1,024-target chunks on the idle 7763. The 7K62 is a shared host; we select a fixed subset of 16 initially idle physical cores on one socket and their siblings, record background load, and run 16 and 32 workers. This limited allocation provides additional architectural coverage. All score sums and RapidAffine full-array hashes agree with the local reference.

\begin{table}[htbp]
\centering\small
\caption{Dual-socket portability measurements, medians of three repeats (effective GCUPS). Small grid results use 1,048,576 pairs, stream results use 33,554,432 independent pairs. Parasail uses the previously selected local striped-sat kernel and the better of global scan-16 and striped-16. Prepared timing and full-call timing independently select the best observed RapidAffine executor per worker count. The 7K62 rows are limited-allocation measurements on a shared host. Exact strategies and per-repeat ranges are archived.}
\label{tab:remote-hpc}
\setlength{\tabcolsep}{3pt}
\input{tables/hpc-remote-rows}
\end{table}

On the 7763, using both physical-core sockets increases prepared local and global rates by factors of 1.75 and 1.78 relative to 64 workers. The 128-worker thread stream reaches 2,350.6 full-call GCUPS versus 1,788.1 for processes. Native Parasail achieves its highest stream rate at 256 workers (1,806.4 GCUPS), giving a best-configuration full-call ratio of 1.30. The two-socket placement and worker count both affect these measurements; the same data and affinity order make the within-host comparisons reproducible.

%% file: tables/hpc-remote-rows.tex
\begin{tabular}{@{}llrrrrrrr@{}}
\toprule
& & & \multicolumn{3}{c}{Prepared} & \multicolumn{3}{c}{Full call}\\
\cmidrule(lr){4-6}\cmidrule(lr){7-9}
Host & Grid & Workers & RapidAffine & Parasail & Ratio & RapidAffine & Parasail & Ratio\\
\midrule
EPYC 7763 & local & 64 & 1,640.0 & 687.7 & 2.38 & 1,093.4 & 668.3 & 1.64 \\
EPYC 7763 & local & 128 & 2,877.9 & 1,306.0 & 2.20 & 1,011.4 & 1,232.0 & 0.82 \\
EPYC 7763 & local & 256 & 2,613.7 & 1,561.8 & 1.67 & 685.0 & 1,396.0 & 0.49 \\
EPYC 7763 & global & 64 & 1,521.7 & 293.8 & 5.18 & 1,034.9 & 290.6 & 3.56 \\
EPYC 7763 & global & 128 & 2,707.6 & 571.8 & 4.74 & 997.6 & 555.3 & 1.80 \\
EPYC 7763 & global & 256 & 2,539.4 & 631.6 & 4.02 & 678.1 & 605.6 & 1.12 \\
EPYC 7763 & stream & 64 & 1,737.7 & 695.5 & 2.50 & 1,608.9 & 694.4 & 2.32 \\
EPYC 7763 & stream & 128 & 2,696.5 & 1,386.3 & 1.95 & 2,350.6 & 1,381.4 & 1.70 \\
EPYC 7763 & stream & 256 & 2,615.4 & 1,818.0 & 1.44 & 2,214.1 & 1,806.4 & 1.23 \\
EPYC 7K62 & local & 16 & 389.1 & 176.7 & 2.20 & 365.5 & 176.0 & 2.08 \\
EPYC 7K62 & local & 32 & 416.7 & 258.0 & 1.62 & 379.7 & 256.4 & 1.48 \\
EPYC 7K62 & global & 16 & 352.8 & 74.3 & 4.75 & 334.9 & 74.1 & 4.52 \\
EPYC 7K62 & global & 32 & 397.3 & 96.1 & 4.13 & 363.9 & 95.9 & 3.80 \\
\bottomrule
\end{tabular}

%% file: sections/A_candidate_results.tex
\begin{table}[htbp]
\centering
\caption{Real heuristic candidate-refinement workload at 64 workers, median seconds over three repetitions. Both alignment paths consume exactly 146,769 candidates and return one result for each.}
\label{tab:uniref-candidates}
\begin{tabular}{lrrrr}
\toprule
Operation & Prefilter & Native align & Adapter export & Adapter refine\\
\midrule
Score & 1.756 & 2.179 & 0.091 & 0.610\\
Trace + SI & 1.756 & 2.529 & 0.091 & 0.964\\
\bottomrule
\end{tabular}
\end{table}

The complete native and adapter pipeline medians (including candidate selection) are 3.932 and 2.464 s for score, and 4.280 and 2.811 s for trace + SI (ratios 1.60 and 1.52). The MMseqs2 native result database and the RapidAffine TSV have distinct encodings. All candidate scores emitted by the adapter match the exhaustive matrix. The candidate set represents 122,559,959,048 logical DP cells out of 420,666,207,072. The fraction of queries for which the candidate set contains an exhaustive maximum is 55.0\% under the specified raw-score objective and prefilter settings. Disjoint database representatives may lack significant homologs among targets; this statistic measures unthresholded score-maximizer coverage independently of biological homology recall. For the forced-pair baseline we also chose a deterministic $12\times12$ subset containing both longest sequences, retrieved and independently re-scored all 144 MMseqs2 paths, and observed zero differences from the reference optimal scores.

%% file: sections/5_reproducibility.tex
\section{Artifacts and reproducibility}
\label{sec:reproducibility}
The companion archive \code{reproducibility.tar.gz} includes a Git bundle, the six Cartesian corpora, original UniProt FASTA samples, benchmark sources, controls, complete validation logs and source provenance. Its README maps successive implementation revisions to the archived reports and reproducing commands. The implementation and published package retain Biopython's licensing terms.

The separate \path{uniref90_reproducibility.tar.gz} includes both sampled products, accession mappings, native comparator sources, the evaluation harnesses, all recorded repeats, strategy selections, validation, frequency sampling, amortization and additional dual-socket results. Both archives contain SHA-256 manifests and instructions to regenerate the measured results. The manuscript tables and figures derive from these records.